\documentclass[11pt,reqno]{amsart}
\usepackage[T1]{fontenc}
\usepackage{lmodern,amssymb,mathtools,booktabs,needspace}
\usepackage[expansion=false]{microtype}
\usepackage[letterpaper,textwidth=6.2in,textheight=9in,centering]{geometry}
\usepackage[hidelinks,pdfencoding=auto]{hyperref}
\hypersetup{pdftitle={A Hierarchy of Fusion Categories by Pivotal Height},
  pdfauthor={Ce Shen},pdfkeywords={fusion category, pivotal structure,
  sphericalization, universal grading, Lagrangian algebra},
  pdfsubject={Fusion categories and pivotal structures}}
\usepackage{bookmark}

\newtheorem{major}{Theorem}

\newtheorem{theorem}{Theorem}[section]
\newtheorem{lemma}[theorem]{Lemma}
\newtheorem{prop}[theorem]{Proposition}
\newtheorem{cor}[theorem]{Corollary}
\numberwithin{equation}{section}

\newcommand{\C}{\mathcal C}
\newcommand{\D}{\mathcal D}
\newcommand{\T}{\mathcal T}
\newcommand{\R}{\mathcal R}
\newcommand{\E}{\mathcal E}
\newcommand{\F}{\mathcal F}
\newcommand{\PP}{\mathcal P}
\newcommand{\SphC}{\widetilde{\C}}
\newcommand{\CC}{\mathbb C}
\newcommand{\ZZ}{\mathbb Z}
\newcommand{\one}{\mathbf 1}
\newcommand{\eps}{\varepsilon}
\newcommand{\id}{\mathrm{id}}
\newcommand{\ab}{\mathrm{ab}}
\newcommand{\ad}{\mathrm{ad}}
\newcommand{\rev}{\mathrm{rev}}
\newcommand{\vct}{\mathrm{Vec}}
\newcommand{\univ}{\mathrm{U}}
\newcommand{\cyc}[1]{\ZZ/#1\ZZ}
\newcommand{\arx}[1]{\href{https://arxiv.org/abs/#1}{arXiv:#1}}
\DeclareMathOperator{\rk}{rk}
\DeclareMathOperator{\FP}{FPdim}
\DeclareMathOperator{\Aut}{Aut}
\DeclareMathOperator{\Inv}{Inv}
\DeclareMathOperator{\Hom}{Hom}
\DeclareMathOperator{\ord}{ord}
\DeclareMathOperator{\Irr}{Irr}
\DeclareMathOperator{\Piv}{Piv}
\DeclareMathOperator{\Sph}{Sph}
\DeclareMathOperator{\Ext}{Ext}
\DeclareMathOperator{\htwo}{ht_2}

\makeatletter
\renewcommand{\@setauthors}{%
  \begin{center}
    {\small\scshape\authors\par}
    \vspace{4pt}
    \footnotesize
    \def\address##1##2{##2\par}
    \def\email##1##2{\href{mailto:##2}{\texttt{##2}}\par}
    \addresses
  \end{center}
  \global\let\addresses\@empty
}
\makeatother

\title[Pivotal Height of Fusion Categories]{A Hierarchy of Fusion Categories by Pivotal Height}
\author{Ce Shen}
\address{Beijing Institute of Mathematical Sciences and Applications (BIMSA)\\
  Huairou District, Beijing 101408, China}
\email{shence@bimsa.cn}
\date{December 16, 2026}
\subjclass[2020]{Primary 18M20}
\keywords{Fusion category, pivotal structure, sphericalization, universal grading,
  Lagrangian algebra}

\begin{document}

\begin{abstract}
We introduce the \emph{pivotal height} of a complex fusion category.
A fusion category has height $0$ precisely when it admits a spherical
structure, and height $\infty$ precisely when it admits no pivotal structure.
The positive finite heights form a strict hierarchy among pivotal
fusion categories admitting no spherical structure. At finite height
$r$, the least possible order of the slope, the ratio of left to
right dimensions, is $2^r$.

The height measures the divisibility by two of the degree of the sign
object in the abelianized universal grading group of the sphericalization.
Starting from any nonpivotal fusion category, we construct a tower
of heights $0,1,2,\ldots$ by adjoining successive roots of the sign
in the pivotal cover. Our constructions recover the counterexamples of \cite{LZ}
and \cite{LWZ} at heights $\infty$ and $1$, respectively. More generally,
every finite group with a distinguished central element of order
dividing two occurs as the universal grading group of a sphericalization
with its sign degree.

For modules over a connected \'etale algebra in a modular category,
we compute the height from the modular $S$-matrix and the multiplicities
of the simple constituents of the algebra. Any finite set of heights
occurs on boundaries of a single modular category.
\end{abstract}

\maketitle

\part{The intrinsic theory of pivotal height}\label{part:intrinsic}

\section{Introduction}
\begingroup
\setlength{\abovedisplayskip}{8pt plus 2pt minus 2pt}
\setlength{\belowdisplayskip}{8pt plus 2pt minus 2pt}
\setlength{\abovedisplayshortskip}{4pt plus 2pt minus 1pt}
\setlength{\belowdisplayshortskip}{6pt plus 2pt minus 1pt}

Etingof, Nikshych and Ostrik conjectured that every fusion category
admits a pivotal structure \cite[Conjecture~2.8]{ENO}. Lin and Zheng
constructed a counterexample of rank $48$ \cite[Theorem~1.1]{LZ}.
Lin, Wang and Zheng then exhibited a pivotal fusion category admitting
no spherical structure \cite[Corollary~3.2]{LWZ}. How far can a
pivotal fusion category be from admitting a spherical structure?

Let $\C$ be a fusion category over $\CC$. A pivotal structure, or
\emph{pivot}, is a monoidal natural isomorphism
$j:\mathrm{Id}_{\C}\to(-)^{**}$. For a simple object $X$, the left
and right traces of $\id_X$ give nonzero dimensions $d^L_j(X)$ and
$d^R_j(X)$. The \emph{slope} $s_j$ is a tensor automorphism of
the identity \cite[\S4C]{BV}. Its value on $X$ is
\[
                       s_j(X)=\frac{d^L_j(X)}{d^R_j(X)} .
\]
Its order $\ord(s_j)$ is the least $m\ge1$ such that $s_j(X)^m=1$
for every simple $X$. It is finite because the values on simples
form a finite subgroup of $\CC^\times$. A pivot is \emph{spherical}
if its two traces agree on every endomorphism. By semisimplicity
this is equivalent to $\ord(s_j)=1$.

Whenever the set $\Piv(\C)$ of pivots is nonempty, the minimum
of $\ord(s_j)$ over this set is a power of two. Every power of two
occurs along a single tower obtained by adjoining successive square roots.

\subsection{From the two lifts to pivotal height}\label{sec:introsign}
Every simple $X$ is isomorphic to $X^{**}$ \cite[Proposition~2.1]{ENO}.
The difficulty is to choose the isomorphisms compatibly with tensor
products. The \emph{sphericalization} $\SphC$ keeps two normalized
choices for each simple, even when $\C$ has no pivot. It is a
spherical fusion category with a forgetful tensor functor
$F:\SphC\to\C$. The two simple objects over $X$, called its
\emph{lifts}, are $(X,\phi_X)$ and $(X,-\phi_X)$, where
$\phi_X:X\to X^{**}$ has the normalization of Section~\ref{sec:lifts}.
The two lifts of the unit are $\one$ and the \emph{sign object}
$\eps=(\one,-1)$. Tensoring on either side by $\eps$ exchanges
the lifts of every simple.

Suppose $\C$ has a pivot $j$. On a simple lift $Y=(X,\phi)$,
write $j_X=\lambda_Y\phi$ by Schur's lemma. Changing lifts negates
$\lambda_Y$. Monoidality requires $\lambda_W=\lambda_Y\lambda_{Y'}$
whenever $W$ is a simple summand of $Y\otimes Y'$. In particular
$\lambda_\eps=-1$. Thus we seek multiplicative labels on the
simples of $\SphC$ that distinguish the two lifts of the unit.

A \emph{grading} of a fusion category $\mathcal A$ assigns a group
element to each simple class so that every summand of a product has
the product of the two labels. The \emph{universal grading group}
$\univ(\mathcal A)$ has a generator $\deg X$ for each simple class
and the relations \cite[\S3.2]{GN}
\[
    \deg Z=\deg X\deg Y
    \quad\text{whenever } Z \text{ is a simple summand of } X\otimes Y .
\]
Every grading factors uniquely through this one. The group is finite
since every degree is represented by a simple object
(Section~\ref{sec:components}).

Apply this construction to $\SphC$. The scalars $\lambda_Y$ define
a character of its universal group, hence factor through the
abelianization. Write
\[
 G=\univ(\SphC),\qquad z=\deg\eps,\qquad
 H=G_{\ab}=G/[G,G],\qquad a=[z]\in H .
\]
We call $(G,z)$ the \emph{marked grading group} of $\C$.
Here $[G,G]$ is the commutator subgroup, and $[g]$ denotes the class
of $g$ in $H$. We write $H$ additively. Since $\eps$ commutes with
every object and $\eps^2\simeq\one$, we have $z\in Z(G)$, $z^2=1$
and $2a=0$. The object $\eps$ is always distinct from the unit.
Its degree $z$ can be trivial, and even a nontrivial $z$ can vanish
in $H$.

A character $\chi:H\to\CC^\times$ with $\chi(a)=-1$ must satisfy
$\chi(u)^{2^r}=-1$ whenever $a=2^ru$. Thus each further division
of $a$ by two doubles the lower bound on the order of $\chi$.
For an element $u$ of a finite abelian group $M$ define its
\emph{$2$-height}, and then the \emph{pivotal height} of $\C$, by
\[
 \htwo(u;M)=\sup\{r\in\ZZ_{\ge0}:u\in 2^rM\},\qquad
 h(\C)=\htwo(a;H).
\]
Here $2^rM=\{2^rv:v\in M\}$. Among elements killed by two, only
zero has infinite height.

\begin{major}[Universal grading criterion and pivotal height]\label{main:height}
Pivots on $\C$ are in bijection with characters $\chi$ of $H$
satisfying $\chi(a)=-1$. For either lift $Y$ of a simple $X$,
the corresponding slope satisfies $s_j(X)=\chi([\deg Y])^{-2}$.
At finite height,
\[
            \min_{j\in\Piv(\C)}\ord(s_j)=2^{h(\C)} .
\]
In particular, with $G^2=\langle g^2:g\in G\rangle$, the position
of the sign degree gives the following trichotomy.
\smallskip
\begin{center}
\normalfont
\begin{tabular*}{.96\linewidth}{@{\extracolsep{\fill}}lccc@{}}
\toprule
Sign degree & Pivotal structure & Spherical structure & Height\\
\midrule
$z\in[G,G]$ & No & No & $\infty$ \\
$z\in G^2\setminus[G,G]$ & Yes & No & $0<h(\C)<\infty$ \\
$z\notin G^2$ & Yes & Yes & $0$ \\
\bottomrule
\end{tabular*}
\end{center}
\end{major}
\smallskip

Pivotality means that the sign survives in $H$, and sphericality
that it survives in $H/2H$. Indeed $G^2[G,G]=G^2$ since $G/G^2$
has exponent dividing two and is abelian.

Theorem~\ref{main:height} also gives an intrinsic formula, with $\min\varnothing=\infty$.
\[
 \boxed{\displaystyle
 h(\C)=\min\{r\in\ZZ_{\ge0}:\exists\,j\in\Piv(\C)
                          \text{ with }s_j^{\,2^r}=\id\}.}
\]
Thus height counts how many squarings it takes to make all the ratios
$d^L_j(X)/d^R_j(X)$ equal to one, minimized over the choice of pivot.

\subsection{Adjoining roots and the hierarchy}\label{sec:introtower}
Let $\F$ be any fusion category without a pivot. In its pivotal
cover, where the isomorphism $X\to X^{**}$ need not be normalized,
we can adjoin a $2^r$-th root of the sign. For $r\ge0$ put
\[
 t_r=(\one,e^{\pi i/2^r}),\qquad
 t_r^{\,2^r}\simeq\eps_\F,\qquad
 \PP_{2^r}(\F)=\langle\widetilde\F,t_r\rangle .
\]
The brackets denote the generated fusion subcategory.
Since $t_{r+1}^2\simeq t_r$, we have
\[
 \widetilde\F=\PP_1(\F)\subsetneq\PP_2(\F)\subsetneq\PP_4(\F)
              \subsetneq\PP_8(\F)\subsetneq\cdots .
\]
Each step is a faithful $\cyc2$-extension with the preceding category
as neutral component. The first is the square-root construction of
\cite[Theorem~3.1]{LWZ}.

Write $\mathfrak C_{\le r}$ for the class of complex fusion categories
of height at most $r$, allowing $r=\infty$, and $\mathfrak C_{<\infty}$
for those of finite height. The rank $\rk(\C)$ counts simple
isomorphism classes.

\begin{major}[The hierarchy of pivotal heights]\label{main:hierarchy}
For any nonpivotal $\F$, the tower above satisfies
\[
 h(\PP_{2^r}(\F))=r,\qquad
 \rk(\PP_{2^r}(\F))=2^{r+1}\rk(\F)\qquad(r\ge0).
\]
Consequently the inclusions
\[
 \mathfrak C_{\le 0}\subsetneq\mathfrak C_{\le 1}
 \subsetneq\mathfrak C_{\le 2}\subsetneq\cdots
 \subsetneq\mathfrak C_{<\infty}\subsetneq\mathfrak C_{\le\infty}
\]
are strict. The first class consists of the categories admitting a
spherical structure, and $\mathfrak C_{<\infty}$ consists of those
admitting a pivotal structure.

At each height, including infinity, there are infinitely many
pairwise inequivalent fusion categories. Any finite set of heights
can be realized at a common rank with a common universal grading group.
\end{major}

Why does each step double the minimum? Every pivot $j$ on $\PP_{2^r}(\F)$ gives
$\eps_\F$ dimension $-1$. Otherwise its restriction to $\widetilde\F$
would differ from the canonical pivot by a character detecting the
sign, giving a pivot on $\F$. Hence $d^R_j(t_r)^{2^r}=-1$, so
$s_j(t_r)=d^R_j(t_r)^{-2}$ has order $2^r$. The pivot inherited
from the cover attains this bound on all of $\PP_{2^r}(\F)$.

Set $N=2^r$. Over each simple $X$, the allowed multiples of $\phi_X$
are now indexed by the group $\mu_{2N}$ of $2N$-th roots of unity.
Table~\ref{tab:roots} starts with the rank-$48$ category of \cite{LZ}.
\begin{table}[!htb]
\centering\small
\caption{The root tower starting from the Lin--Zheng category.}\label{tab:roots}
\begin{tabular*}{.96\linewidth}{@{\extracolsep{\fill}}ccccrr@{}}
\toprule
Height & $N$ & Phases & Marked group $(G,z)$ & Rank & Least slope order\\
\midrule
$\infty$ & ---   & ---             & $(1,1)$             & $48$   & ---\\
$0$      & $1$   & $\{\pm1\}$      & $(\cyc{2},1)$       & $96$   & $1$\\
$1$      & $2$   & $\mu_4$         & $(\cyc{4},2)$       & $192$  & $2$\\
$2$      & $4$   & $\mu_8$         & $(\cyc{8},4)$       & $384$  & $4$\\
$3$      & $8$   & $\mu_{16}$      & $(\cyc{16},8)$      & $768$  & $8$\\
$4$      & $16$  & $\mu_{32}$      & $(\cyc{32},16)$     & $1536$ & $16$\\
$r$      & $2^r$ & $\mu_{2^{r+1}}$ & $(\cyc{2^{r+1}},2^r)$ & $96\cdot2^r$ & $2^r$\\
\bottomrule
\end{tabular*}
\end{table}

An eighth root gives height three and rank $768$. The ranks in
Table~\ref{tab:roots} need not be minimal. For the nonpivotal input of
\cite[Theorem~2.1]{LWZ}, the first proper extension is precisely
the counterexample of \cite[Corollary~3.2]{LWZ}.

\subsection{Realizing a prescribed marked group}\label{sec:introreal}
The cyclic group in Table~\ref{tab:roots} records the powers of the new root.
Can we replace it by an arbitrary finite group $\Gamma$ and specify
which element represents the sign?

Let $c\in Z(\Gamma)$ satisfy $c^2=1$, allowing $c=1$.
Write $\ell_g$ for the line in degree $g$ of the category
$\vct_\Gamma$ of $\Gamma$-graded vector spaces. For any fusion
category $\F$, we can identify the sign with $\ell_c$ in a quotient of
the Deligne product. Take right modules over the central algebra
$\one\oplus(\eps_\F\boxtimes\ell_c)$ and set
\begin{equation}\label{diagonal}
 \boxed{\displaystyle
 \C_\F(\Gamma,c)=
 \bigl(\widetilde\F\boxtimes\vct_\Gamma\bigr)_{
            \one\oplus(\eps_\F\boxtimes\ell_c)} .}
\end{equation}
We call this operation \emph{diagonal condensation}. For the two
lifts $X_\pm$ of a simple $X$, it identifies $(X_+,g)$ with
$(X_-,gc)$. In a tensor product, each negative output sign therefore
shifts the group label by $c$ (see \eqref{fusionrule}).

\begin{major}[Explicit realization of marked groups]\label{main:realization}
Let $(G_\F,z_\F)$ be the marked grading group of $\F$. Then
$\E=\C_\F(\Gamma,c)$ satisfies
\[
 \rk(\E)=|\Gamma|\rk(\F),\qquad
 (G_\E,z_\E)=(G_\F\times\Gamma,(z_\F,c)),
\]
\[
 h(\E)=\min\{h(\F),\htwo([c];\Gamma_{\ab})\}.
\]
If $\F$ has no pivot and $\univ(\F)=1$, then $\E$ has marked
group $(\Gamma,c)$ and $\univ(\E)\simeq\Gamma/\langle c\rangle$.
\end{major}

The tower of Section~\ref{sec:introtower} is the cyclic case of
diagonal condensation. Proposition~\ref{cyclicquot} gives a tensor
equivalence
\[
 \boxed{\displaystyle
 \PP_{2^r}(\F)\simeq\C_\F(\cyc{2^{r+1}},2^r).}
\]
The image of the degree-one line $\ell_1$ in the quotient corresponds
to $t_r$. Its $2^r$-th power is the image of $\ell_{2^r}$, which
condensation identifies with the sign $\eps_\F$.

\begin{cor}[Realization at rank $48|\Gamma|$]\label{rank48}
For the rank-$48$ category $\F$ of \cite{LZ}, every such pair
$(\Gamma,c)$ occurs at rank $48|\Gamma|$. In particular,
$\C_\F(\cyc{2^{r+1}},2^r)$ has precisely $2^r$ pivots, all of
slope order $2^r$.
\end{cor}

The quaternion group shows why it matters that $\Gamma$ may be
nonabelian. In $Q_8$ the central element $-1=[i,j]$ is nontrivial
but disappears in the abelianization. Hence $\C_\F(Q_8,-1)$ has
no pivot. Table~\ref{tab:fixed} realizes all three cases of
Theorem~\ref{main:height} at the same rank and with the same
ordinary universal grading group.
\begin{table}[!htb]
\centering\small
\caption{Three outcomes at rank $384$ with $\univ(\C)\simeq(\cyc2)^2$.}\label{tab:fixed}
\begin{tabular*}{.92\linewidth}{@{\extracolsep{\fill}}llc@{}}
\toprule
Marked group & Position of the sign degree & Height \\
\midrule
$((\cyc2)^3,(1,0,0))$ & Outside the subgroup of squares & $0$\\
$(\cyc4\times\cyc2,(2,0))$ & A nonzero double in the abelianization & $1$\\
$(Q_8,-1)$ & A commutator & $\infty$\\
\bottomrule
\end{tabular*}
\end{table}

The root construction needs only a nonpivotal input. To prescribe
the entire marked group we must also remove the factor $G_\F$.
Theorem~\ref{universality} shows how to do this starting from
\emph{any} nonpivotal category, independently of the rank-$48$ example.

\subsection{Computing height from modular data}\label{sec:introalg}
Theorem~\ref{main:height} uses the fusion rules of the sphericalization.
When a category is given as a category of modules, can we compute
the height without constructing the two lifts of each simple?

Let $\D$ be a modular category with $S$-matrix $S$, twist $\theta$
and simple objects $X_i$. Let $A$ be a connected \'etale algebra
in $\D$, and let $n$ be the column vector with entries $n_i=[A:X_i]$.
Write $\D_A$ for the fusion category of right $A$-modules and
$\Inv(\D)$ for the group of invertible simple classes.

\begin{major}[Modular criterion]\label{main:modular}
With $\min\varnothing=2^\infty=\infty$,
\[
 \boxed{\displaystyle
 2^{h(\D_A)}=\min_{\substack{g\in\Inv(\D)\\ (Sn)_g\ne0}}\ord(g^2).}
\]
If $\theta_A\ne\id_A$, its $+1$-eigenspace $B$ is a connected
\'etale algebra and there is a spherical equivalence
$\D_B\simeq\widetilde{\D_A}$ taking the $-1$-eigenspace to the sign.
If, in addition, $A$ is Lagrangian, the category $\D_B^0$ of local
modules has Frobenius--Perron dimension four.
\end{major}

Thus one keeps the invertible rows $g$ with $(Sn)_g\ne0$.
An empty list means there is no pivot. A surviving row with $g^2=1$
gives a spherical structure. Once the algebra is known to exist,
this test uses neither its multiplication constants nor the fusion
rules of $\D_A$. It refines the dimension obstruction of
\cite[Proposition~2.1]{LZ}.

A single simple constituent can also witness an obstruction.
Writing $W=\univ(\D)$ additively, Corollary~\ref{witness} gives,
for every integer $r\ge0$,
\[
 h(\D_A)>r\quad\Longleftrightarrow\quad
 \exists\, X\subset A\ \text{simple with }\theta_X=-1
                    \text{ and }\deg X\in2^{r+1}W .
\]
In particular, a negative-twist constituent of degree zero detects
failure of pivotality, and one of degree in $2W$ detects failure of
sphericality. These are the two tests of Theorem~\ref{main:height} expressed
in the ambient category.

\subsection*{Dependence on the boundary}
Pivotal height is not a Morita invariant. In fact, for every $R\ge1$,
Theorem~\ref{onebulk} gives a single modular category $\D$ and
Lagrangian algebras $A_0,\ldots,A_R,A_\infty$ in $\D$ whose
boundary fusion categories $\E_i=\D_{A_i}$ satisfy
\[
 Z(\E_0)\simeq Z(\E_1)\simeq\cdots\simeq Z(\E_R)
            \simeq Z(\E_\infty)\simeq\D,\qquad h(\E_i)=i .
\]
The equivalences of Drinfeld centers are braided. Thus even within
one Morita equivalence class, any prescribed finite list of heights
can occur.

\subsection*{Organization}
Sections~\ref{sec:sign} and~\ref{sec:height} prove Theorem~\ref{main:height}
and determine all slope orders. Section~\ref{sec:roots} constructs
the tower in Theorem~\ref{main:hierarchy}. Section~\ref{sec:real} proves
Theorem~\ref{main:realization}, and Section~\ref{sec:examples} completes the
fixed-rank assertion of Theorem~\ref{main:hierarchy}.

Part~\ref{part:modular} develops the modular approach.
Section~\ref{sec:cond} recovers the sphericalization by condensation,
and Section~\ref{sec:lift} proves Theorem~\ref{main:modular}.
Section~\ref{sec:bulk} proves the boundary result. We conclude with
questions in Section~\ref{sec:questions}.
\endgroup

\Needspace{10\baselineskip}
\section{The sign of the sphericalization}\label{sec:sign}
We first identify the characters that distinguish the two lifts of the
unit. We then show that their values on the other lifts determine every
pivot, including its slope.

\subsection{Conventions}
A fusion category is a rigid semisimple $\CC$-linear tensor category
with simple unit, finite-dimensional morphism spaces and finitely many
simple isomorphism classes. Its fusion rules give the multiplicities
in tensor products of simples.

We use left duals. Tensorators and the canonical
identifications for strong monoidal functors are understood.
Write $\Irr(\C)$ for a set of representatives of the simple objects,
so $\rk(\C)=|\Irr(\C)|$. For $X$ simple, the notation $X\subset Y$
means that $X$ occurs as a direct summand of $Y$, and $[Y:X]$ is its
multiplicity. Write $\Piv(\C)$ and $\Sph(\C)$ for the sets of pivotal
and spherical structures for the chosen duality. For a pivot $j$ the
right dimension is
\[
 d^R_j(X)=\mathrm{ev}_{X^*}(j_X\otimes\id_{X^*})\mathrm{coev}_X,
 \qquad d^L_j(X)=d^R_j(X^*).
\]
On simple objects these dimensions are nonzero. The ratio
$s_j(X)=d^L_j(X)/d^R_j(X)$ defines a tensor automorphism of the
identity. In a fusion category equality of the two dimensions on
simples is equivalent to sphericality.

\subsection{The two lifts of a simple object}\label{sec:lifts}
Let $\delta:\mathrm{Id}_\C\to(-)^{****}$ denote the canonical Radford
isomorphism. Recall from \cite[Remark~3.1 and Proposition~5.14]{ENO},
\cite[\S2.4.4]{DGNO} and \cite[\S5.1]{Ostrik} that $\SphC$ has objects
$(X,\phi)$ with $\phi:X\to X^{**}$ invertible and
$\phi^{**}\phi=\delta_X$. A morphism $f:(X,\phi)\to(Y,\psi)$ satisfies
$f^{**}\phi=\psi f$. Tensor products use $\phi\otimes\psi$ with the
canonical identification of the double dual of a tensor product.
The category $\SphC$ is spherical with pivot
$\widetilde j_{(X,\phi)}=\phi$, and the forgetful functor $F$ maps
simples to simples.

To see why there are two lifts, fix a simple $X$ and any isomorphism
$u:X\to X^{**}$. By Schur's lemma $u^{**}u=\alpha\delta_X$ for a
nonzero scalar $\alpha$. The normalization of $\phi=tu$ is precisely
$t^2\alpha=1$. The two roots give $(X,\pm\phi_X)$, and the morphism
condition shows that no nonzero map connects them. The two lifts have
opposite dimensions.

In particular $d_\eps=-1$ and $\eps^2\simeq\one$. Both
$\eps\otimes(X,\phi)$ and $(X,\phi)\otimes\eps$ identify with
$(X,-\phi)$. These identifications let $\eps$ commute naturally
with every object, giving it a \emph{half-braiding} with
self-braiding $+1$. This property will allow us to take central
quotients in Section~\ref{sec:real}.

\subsection{Grading components and the sign}\label{sec:components}
Grouping the simples of a $K$-grading by degree gives a decomposition
\[
 \C=\bigoplus_{g\in K}\C_g,\qquad
 \C_g\otimes\C_h\subseteq\C_{gh},\qquad
 (\C_g)^*=\C_{g^{-1}} .
\]
Here $\C_g$ consists of direct sums of simples of degree $g$.
Such objects are called \emph{homogeneous}. The grading is
\emph{faithful} if every component is nonzero. The universal grading
is faithful by the presentation in Section~\ref{sec:introsign}.
Indeed the degrees that occur contain the identity and are closed
under inverses and products. For products, choose any simple summand
of the tensor product. These degrees therefore form a subgroup, and
they generate $\univ(\C)$. In particular $|\univ(\C)|\le\rk(\C)$.

In every grading the \emph{neutral component} $\C_1$ contains
$X\otimes X^*$ for each simple $X$. The fusion subcategory generated
by these objects is called the \emph{adjoint subcategory} $\C_{\ad}$.
For the universal grading the neutral component is exactly
$\C_{\ad}$ \cite[Theorem~3.5 and Corollary~3.7]{GN}. This gives a
useful test for universality. If a faithful $K$-grading has neutral
component $\C_{\ad}$, the surjection $\univ(\C)\to K$ is an
isomorphism. Indeed each element of its kernel occurs as the degree
of a simple in $\C_{\ad}$ and must therefore be the identity.

For a short calculation, consider the Ising fusion rules on the three
simples $\one,\psi,\sigma$,
\[
 \psi\otimes\psi\simeq\one,\qquad
 \psi\otimes\sigma\simeq\sigma\otimes\psi\simeq\sigma,
 \qquad \sigma\otimes\sigma\simeq\one\oplus\psi .
\]
Every grading puts $\psi$ in the neutral component, since $\psi$ and $\one$
occur in the same product. The degree of $\sigma$ squares to $1$ and can
be nontrivial. Assigning degree $0$ to $\one,\psi$ and degree $1$ to $\sigma$
gives a faithful $\cyc2$-grading. Thus the universal group is $\cyc2$,
and its nontrivial degree is represented by the noninvertible simple $\sigma$.

The same fusion relations control tensor automorphisms of the identity.
By Schur's lemma such an automorphism acts by a scalar on each simple.
The tensor condition is precisely the multiplication rule for those
scalars. Conversely, scalars obeying this rule extend by semisimplicity
to a tensor automorphism. Thus \cite[Proposition~3.9]{GN}
\[
 \Aut_\otimes(\mathrm{Id}_{\C})\simeq\Hom(\univ(\C),\CC^\times).
\]
We will also call such an automorphism a character of $\C$.

We retain $G,z,H,a$ from the introduction. We say that a character
$\chi$ of $H$ \emph{detects} $a$ if $\chi(a)=-1$. Since $\eps$ commutes
with every simple, $z$ is central in $G$.
If $Y$ is simple in $\SphC$, write $\overline{\deg}(Y)=[\deg Y]\in H$ for its
degree after abelianization.

\begin{prop}[The grading quotient]\label{quot}
The sequence
\[
 \cyc{2}\xrightarrow{\,1\mapsto z\,}\univ(\SphC)
       \xrightarrow{F_*}\univ(\C)\longrightarrow 1
\]
is exact. In particular $\univ(\C)_{\ab}\simeq H/\langle a\rangle$.
The first arrow need not be injective.
\end{prop}

\begin{proof}
The functor $F$ preserves the fusion relations and kills $z$.
In the quotient by $\langle z\rangle$ the two lifts of $X$ have the
same degree. Assign that degree to $X$. If $Z\subset X\otimes Y$,
decomposing the product of any lifts of $X,Y$ gives some lift of $Z$
because $F$ preserves direct sums and sends simples to simples.
This proves that the assignment satisfies every defining relation
and gives the inverse. Abelianization preserves the quotient.
\end{proof}

\subsection{Descent}
Bartlett expressed the pivotal equations in terms of operators on
fusion spaces \cite[Theorem~5.4 and Lemma~5.14]{Bartlett}. We use
the two lifts of a simple object to turn these equations into
character relations, allowing the universal group to be nonabelian.

To \emph{descend} a pivotal map from $\SphC$ to $\C$, we must obtain
the same map $X\to X^{**}$ from both lifts of $X$. Multiplying the
two maps by opposite scalars achieves this for each $X$ separately.
A character makes the rescalings compatible with tensor products.
The construction from a
character is the one used in the braided case in
\cite[proof of Theorem~5.4]{LR}, applied here after abelianization.

\begin{prop}[Descent of characters]\label{char}
There are bijections
\begin{align*}
 \Piv(\C)&\simeq\{\chi\in\widehat H:\chi(a)=-1\},\\
 \Sph(\C)&\simeq\{\chi\in\widehat H:\chi(a)=-1,\ \chi^2=1\},
\end{align*}
where $\widehat M=\Hom(M,\CC^\times)$ denotes the character group
of a finite abelian group $M$. Under the first bijection, precomposing
the slope character with $F_*$ and passing to the abelianization
gives $\chi^{-2}$.
\end{prop}

\begin{proof}
For a pivot $j$ and a simple $Y=(X,\phi)$ of $\SphC$, write
$j_X=\lambda_Y\phi$ by Schur's lemma. If $W\subset Y\otimes Y'$,
apply the naturality of $j$ to the underlying inclusion and compare
it with the defining morphism condition in $\SphC$. The two identities
give $\lambda_W=\lambda_Y\lambda_{Y'}$. Hence $\lambda$ is a
character of $H$, and the unit condition gives $\lambda_\eps=-1$.

Conversely, given such a character and a simple $X$, choose a lift
$Y=(X,\phi)$ and set
\begin{equation}\label{pformula}
                  j_X=\chi(\overline{\deg}(Y))\phi .
\end{equation}
Changing lifts reverses both signs, so this is independent of the lift.
Extend from simple representatives to a natural isomorphism by
semisimplicity. On every summand inclusion in a product of two lifts,
the character identity and the morphism condition give
$j_{X\otimes X'}=j_X\otimes j_{X'}$ after precomposition with that
inclusion. The images of these inclusions under $F$ are jointly
epimorphic. This proves
monoidality, including when different copies of a simple have different
lifts. The unit condition is immediate.

Writing $\lambda=\chi(\overline{\deg}(Y))$, the two dimensions are
\[
       d^R_j(X)=\lambda d(Y),\qquad d^L_j(X)=\lambda^{-1}d(Y),
\]
since the character takes inverse values on $Y$ and $Y^*$.
Thus $s_j$ pulls back to $\chi^{-2}$. Faithfulness of the grading
and $d(Y)\ne0$ give the second bijection.
\end{proof}

In particular, a sign-valued character detecting $a$ selects a tensor
section of $F$, that is, a tensor functor $J:\C\to\SphC$ with
$FJ\simeq\mathrm{Id}_\C$. Indeed, the fusion subcategory on which
the character is trivial contains exactly one lift of each simple
object. Restricting $F$ to it gives an equivalence, whose inverse
provides $J$. This recovers
the section criterion in \cite[\S5.1]{Ostrik}.

\section{Pivotal height and slope}\label{sec:height}

\subsection{The minimum order}
Suppose $H=\cyc4$ and $a=2$. Then $a$ is divisible by two but
not by four, so its height is one. A character detecting
$a$ must satisfy $\chi(1)^2=-1$. Either choice $\chi(1)=\pm i$
has order four, and $\chi^{-2}$ has order two. In general a single
cyclic summand of $H$ suffices to find the minimum.

\begin{proof}[Proof of Theorem~\ref{main:height}]
Proposition~\ref{char} leaves a finite abelian group calculation.
Characters separate points, and $2a=0$, so the character set is empty
exactly when $a=0$. This is the unique case of infinite height since
$a$ is in the $2$-primary part of $H$. Suppose now $a\ne0$.
Write the subgroup of elements of $2$-power order as
$H_{(2)}=\bigoplus_i\cyc{2^{b_i}}$. The nonzero coordinates of
$a$ have the form $2^{b_i-1}$. Therefore
\[
 r=h(\C)=\min_{i:\,a_i\ne0}(b_i-1).
\]
As $a=2^ru$, any character detecting $a$ satisfies
$\chi(u)^{2^r}=-1$, so its order is divisible by $2^{r+1}$.
A faithful character on a minimizing cyclic factor, extended trivially
to the others, achieves that order. The map $F_*$ is surjective, so
$\ord(s_j)=\ord(\chi^2)=\ord(\chi)/2$. This proves the formula.

For the three cases in the statement, let $\pi:G\to H$ be the
quotient. Then
\[
 \pi^{-1}(0)=[G,G],\qquad
 \pi^{-1}(2H)=G^2[G,G]=G^2.
\]
Indeed $\pi(g^2)=2\pi(g)$ and $G/G^2$ is abelian. Thus the rows
correspond to $a=0$, $0\ne a\in 2H$, and $a\notin 2H$, respectively.
In the last case the minimum slope order is one, as required.
\end{proof}

In the middle row of Theorem~\ref{main:height}, $h(\C)+1$ is the least
$k$ for which the sign has nonzero image in $H/2^kH$. This describes
how the positive finite heights refine the trichotomy.

\subsection{All slope orders}
Write $\exp(H)$ for the exponent of $H$, the least positive integer
annihilating every element of $H$.

\begin{cor}[Orders and multiplicities]\label{count}
For $h=h(\C)<\infty$, the possible slope orders are
\[
       \{m\ge1: 2^h\mid m,\quad 2m\mid\exp(H)\}.
\]
For any $m\ge1$ and at any height, the number of pivots with $s_j^m=1$ is
\[
 N(m)=
 \begin{cases}
 0 & a\in 2mH,\\
 |H/2mH|/2 & a\notin 2mH .
 \end{cases}
\]
The number of pivots of slope order exactly $m$ is
$\sum_{d\mid m}\mu(m/d)N(d)$, where $\mu$ is the M\"obius function.
\end{cor}

\begin{proof}
For a character detecting $a$, the order is even and equals twice the
slope order. This gives the two divisibility conditions by the proof
of Theorem~\ref{main:height}. Conversely, take a character $\psi$ of order $2m$,
which exists by the structure theorem for finite abelian groups. If it
detects $a$ we are done. Otherwise multiply it by a detecting character $\chi_0$ of order
$2^{h+1}$. The product detects $a$ and has the same odd part of its
order as $\psi$. If the $2$-part of $2m$ exceeds $2^{h+1}$, it is
unchanged as well. In the remaining case detection forces the full
$2$-part $2^{h+1}$. This proves sufficiency.

For the count, the required characters factor through $H/2mH$. Evaluation at the
image of $a$ is either trivial or surjective onto $\{\pm1\}$, with
equal fibers in the latter case. The last formula is M\"obius inversion.
\end{proof}

\subsection{Computing height from a single pivot}\label{sec:square}
Theorem~\ref{main:height} computes height from the sphericalization.
Suppose instead that we already know one pivot $j$ on $\C$.
Can we compute $h(\C)$ from $\C$ and $j$ alone?
The key is to find which part of the slope survives a change of pivot.

Put $K=\univ(\C)_{\ab}$ and regard $s_j$ as a character of $K$.
Every other pivot has the form $j\alpha$ for a unique
$\alpha\in\widehat K$. The two dimensions change by reciprocal
factors, so
\[
                  s_{j\alpha}=s_j\alpha^{-2}.
\]
Thus the slopes form one coset of the subgroup of squares in
$\widehat K$. To obtain a spherical pivot, the square roots of the
individual values $s_j(k)$ must fit together to form a character.

\begin{cor}[The obstruction to sphericality]\label{squareclass}
For a pivotal fusion category $\C$, the square class
$[s_j]\in\widehat K/(\widehat K)^2$ is independent of $j$, and
\[
 \C\text{ admits a spherical structure}\quad\Longleftrightarrow\quad
 [s_j]=[1]\ \text{ in }\ \widehat K/(\widehat K)^2 .
\]
\end{cor}

\begin{proof}
The change-of-pivot formula proves independence. The class is trivial
exactly when $s_j=\alpha^2$ for some character $\alpha$, equivalently
when $s_{j\alpha}=1$.
\end{proof}

This is the square class underlying the obstruction for graded
extensions in \cite[Proposition~6.6, Remark~6.7 and Corollary~6.8]{CJN}.
We explain how to read it from the grading of the sphericalization.
Since $a\ne0$, Proposition~\ref{quot} gives a short exact sequence
\begin{equation}\label{ext}
 0\longrightarrow\cyc{2}\xrightarrow{\,1\mapsto a\,}
 H\xrightarrow{q} K\longrightarrow 0 .
\end{equation}
This sequence \emph{splits} if there is a homomorphism $s:K\to H$
with $qs=\id_K$, in which case $H=\langle a\rangle\oplus s(K)$.
Equivalently, there is a character of $H$ with values in $\{\pm1\}$
that sends $a$ to $-1$. By Proposition~\ref{char}, splitting is
therefore equivalent to sphericality of some pivot. In the group
$\Ext^1_{\ZZ}(K,\cyc2)$ of abelian extension classes, this means
that the class of \eqref{ext} vanishes. We now identify that class
with the square class in Corollary~\ref{squareclass}.

\begin{prop}\label{pullback}
Identify $\cyc{2}$ with $\{\pm1\}$. For each pivot $j$, the extension
\eqref{ext} is the pullback of squaring on $\CC^\times$ along the slope
$s_j:K\to\CC^\times$. Thus its class is represented by
$[s_j]\in\widehat K/(\widehat K)^2$. In particular,
$2^{h(\C)}$ divides $\exp(K)$.
\end{prop}

\begin{proof}
For the character $\chi$ of $j$, the map
\[
 H\longrightarrow\{(k,t)\in K\times\CC^\times:t^2=s_j(k)\},
 \qquad u\longmapsto(q(u),\chi(u)^{-1})
\]
is well defined by Proposition~\ref{char}. The group on the right
has componentwise multiplication and projects to $K$ by forgetting
the square root $t$. The displayed map identifies the kernels
and induces the identity on $K$, so it is an isomorphism of extensions. Apply
$\Hom(K,-)$ to the squaring sequence and use the divisibility of
$\CC^\times$ to obtain the asserted description of the class. The
order of a slope divides $\exp(K)$.
\end{proof}

To see the corresponding cocycle explicitly, recall that every pivot
restricts to the same spherical
structure on the neutral component of the $K$-grading. Choose
$t_k^2=s_j(k)$ with $t_0=1$. For a simple $X$ of degree $k$, the
right and left trace contractions of $t_kj_X$ and its inverse are
$t_kd^R_j(X)$ and $t_k^{-1}d^L_j(X)$, which agree. These maps need
not form a pivot. Their defect of monoidality is the sign cocycle
$t_kt_\ell/t_{k+\ell}$ representing the pullback above.

To extract the height from this obstruction, write
$K_{(2)}=\bigoplus_i\cyc{2^{d_i}}$ and express $s_j$ on each cyclic
factor by an exponent $m_i$ relative to a primitive character.
If all $m_i$ are even, $h=0$. Otherwise
\begin{equation}\label{maxrule}
                h(\C)=\max_{i:\,m_i\text{ odd}} d_i .
\end{equation}
Indeed, multiplying $s_j$ by an inverse square changes each $m_i$
by an even integer. Even coordinates and the odd-order component
can be removed, whereas
an odd coordinate has order $2^{d_i}$ under every modification.
The minimum in the proof of Theorem~\ref{main:height} is taken upstairs in $H$,
and the maximum in \eqref{maxrule} downstairs in $K$.

\subsection{Subcategories and products}
We use $\boxtimes$ for the Deligne tensor product. Its simples are the
pairs $X\boxtimes Y$ of simples, with componentwise tensor product.

\begin{cor}\label{prod}
If $\E\subset\C$ is a fusion subcategory then $h(\E)\le h(\C)$.
Moreover $h(\C\boxtimes\D)=\max\{h(\C),h(\D)\}$, with infinity allowed.
\end{cor}

\begin{proof}
Pivots restrict, and the restricted slope order divides the original
one. This gives both lower bounds for a product. For finite heights
take the product of minimizing pivots. Its slope order is the least
common multiple of the two powers of two.
\end{proof}

\subsection{A tower of fusion subcategories}\label{sec:tower}
The values of a slope grade the category with spherical neutral
component \cite[proof of Theorem~1.1]{LWZ}. A minimizing pivot makes
the grading group cyclic of $2$-power order.
For a pivot $j$ of minimum slope order $2^r$, let $\C^{(j)}_i$ be the full
additive subcategory generated by the simples $X$ satisfying
$s_j(X)^{2^i}=1$. The scalar values of $s_j$ form the group of
$2^r$-th roots of unity, since they are closed under multiplication
and inversion and have exponent $2^r$. Thus there is a tower
\[
 \C^{(j)}_0\subset\C^{(j)}_1\subset\cdots\subset\C^{(j)}_r=\C,\qquad
 h(\C^{(j)}_i)\le i.
\]
The first category is spherical for the restricted pivot. At each
step $\C^{(j)}_i$ is faithfully graded by $\cyc2$ with neutral component
$\C^{(j)}_{i-1}$, using the sign $s_j^{2^{i-1}}$ for $i\ge1$.
This notation records the chosen pivot. In the cyclic family
of Section~\ref{sec:roots} every inequality is sharp.

\subsection{Computing the height from fusion rules}
One can compute $H$ and $a$ without first constructing the possibly
nonabelian group $G$. In the abelianization every product relation
becomes a linear relation over $\ZZ$.
Let $\mathbf e_X$ denote the basis vector indexed by a simple class
$X$ of $\SphC$. Form the integer matrix with one column per simple
class and a row $\mathbf e_X+\mathbf e_Y-\mathbf e_Z$
for each nonzero fusion coefficient $N_{XY}^Z=[X\otimes Y:Z]$. Its row lattice presents
$H$ as a quotient of the free abelian group on simples. Smith normal
form replaces the relations by diagonal ones, giving the cyclic
factors of $H$. Apply the same change of generators to $\mathbf e_\eps$
to locate $a$ in these factors.
The proof of Theorem~\ref{main:height} and Corollary~\ref{count} then compute
the height and all slope counts. This procedure requires the
\emph{lifted} fusion rules. The assignment of fusion multiplicities
to the two possible output signs is part of its input.

\Needspace{10\baselineskip}
\section{Adjoining roots of the sign}\label{sec:roots}

The two spherical lifts of a simple object differ by a sign. Allowing
all $2N$-th roots of unity in place of these two signs gives a category
in which we can compute the slope of every pivot directly. This
construction alone will prove the strictness in Theorem~\ref{main:hierarchy}.

\subsection{The cyclic extension}
In Shimizu's pivotal cover $\F^{\mathrm{piv}}$
\cite[Definition~4.1 and Theorem~4.2]{ShP}, the map $\phi:X\to X^{**}$
in a pair $(X,\phi)$ can be any isomorphism. Morphisms and tensor
products are as in Section~\ref{sec:lifts}, and the canonical pivot
on $(X,\phi)$ is $\phi$. Fix $N\ge1$ and put
\[
  \xi=\exp(\pi i/N),\qquad t=(\one,\xi),\qquad
  t^N\simeq\eps_\F,\qquad t^{2N}\simeq\one.
\]
Tensoring on either side by $t$ multiplies $\phi$ by $\xi$.
After $N$ steps this exchanges the two spherical lifts. Define
\[
  \PP_N(\F)=\bigoplus_{k=0}^{N-1} t^k\otimes\widetilde\F
              \ \subset\ \F^{\mathrm{piv}}
\]
as a full additive subcategory. For each simple $X$ choose a spherical
lift $(X,\phi_X)$. The simples over $X$ are precisely
\[
     (X,\zeta\phi_X),\qquad \zeta\in\mu_{2N},
\]
where $\mu_m$ denotes the group of $m$-th roots of unity. Schur's
lemma and the morphism condition distinguish these lifts. The relation
$t^N\simeq\eps_\F$ gives closure under products and duals. Thus
$\PP_N(\F)$ is a pivotal fusion category, faithfully graded by
$\cyc N$ with neutral component $\widetilde\F$.

\begin{prop}[The root construction]\label{roots}
For every fusion category $\F$ and every $N\ge1$,
\[
  \rk(\PP_N(\F))=2N\rk(\F),\qquad
  h(\PP_N(\F))=\min\{h(\F),v_2(N)\},
\]
where $v_2(N)$ is the exponent of two in $N$.
\end{prop}

\begin{proof}
The rank follows from the description of the simples. A pivot differs
from the canonical one by a tensor automorphism of the identity.
Write $\alpha$ for the character of $\univ(\widetilde\F)$ given by its
restriction to $\widetilde\F$, and $\lambda$ for its scalar on $t$.
Writing $\alpha(Y)$ for the value on the degree of a simple $Y$,
we have
\[
                \lambda^N=\alpha(\eps_\F).
\]
Conversely, any such pair defines a tensor automorphism by the scalar
$\lambda^k\alpha(Y)$ on $t^k\otimes Y$. The displayed relation ensures
multiplicativity when a power of $t$ is reduced modulo $N$.

For the resulting pivot $j$ put $u=d^R_j(t)=\xi\lambda$. Since
the canonical pivot is spherical on $\widetilde\F$, we obtain
\[
    u^N=-\alpha(\eps_\F),\qquad
    s_j(t)=u^{-2},\qquad s_j(Y)=\alpha(Y)^{-2}.
\]
The slope order is the least common multiple of the orders of
$u^2$ and $\alpha^2$. There are two possibilities.

If $\alpha(\eps_\F)=1$, then $u^N=-1$. Writing $N=2^r m$ with
$m$ odd, we see that $u^m$ has order $2^{r+1}$. Thus the slope
order is divisible by $2^r$. Equality holds for the trivial
character and $u=\exp(\pi i/2^r)$.

If $\alpha(\eps_\F)=-1$, then $\alpha$ corresponds to a pivot on
$\F$ by Proposition~\ref{char}. The minimum order of $\alpha^2$
is $2^{h(\F)}$ by Theorem~\ref{main:height}, and we may take $u=1$.
This case occurs precisely when $h(\F)$ is finite. Taking the
smaller of the available orders proves the formula.
\end{proof}

\subsection{The first step and the full tower}
For $N=2$ the construction reads
\[
 \PP_2(\F)=\widetilde\F\oplus
          \bigl((\one,i)\otimes\widetilde\F\bigr).
\]
This is the construction of \cite[Theorem~3.1]{LWZ}. The equality
$h(\PP_2(\F))=\min\{h(\F),1\}$ recovers their criterion that
$\PP_2(\F)$ admits a spherical structure precisely when $\F$ does.
Indeed, a spherical pivot would give $(\one,i)$ dimension $\pm1$,
so its square $\eps_\F$ would have dimension $1$. This forces the
second case of the proof with $\alpha^2=1$. For the nonpivotal
input of \cite[Theorem~2.1]{LWZ} we obtain exactly the counterexample
of \cite[Corollary~3.2]{LWZ}, of height one.

Now let $\F$ be any nonpivotal category. The inclusions
$\mu_{2N}\subset\mu_{4N}$ give the tower
\[
 \widetilde\F=\PP_1(\F)\subset\PP_2(\F)\subset\PP_4(\F)
     \subset\PP_8(\F)\subset\cdots,\qquad
 h(\PP_{2^r}(\F))=r .
\]
Each step is a faithful $\cyc2$-extension, graded by the parity of
the exponent of the new root. For $N=2^r$ the canonical slope on
$t^k\otimes Y$ is $\xi^{-2k}$. Its $2^i$-th power is trivial exactly
when $2^{r-i}\mid k$, for $0\le i\le r$. Thus for
$\C=\PP_{2^r}(\F)$ with its canonical pivot $j$, the filtration
of Section~\ref{sec:tower} recovers the initial segment of the root tower,
\[
             \C^{(j)}_i=\PP_{2^i}(\F),\qquad
             h(\C^{(j)}_i)=i \quad (0\le i\le r).
\]

For the rank-$48$ input of \cite[Theorem~1.1]{LZ} we will see
in Proposition~\ref{seed} that $\univ(\widetilde\F)=1$. In this case only the trivial
$\alpha$ occurs. For $N=2^r$ the $N$ solutions of $u^N=-1$ give
exactly $N$ pivots, all with slope of order $N$. At height two,
for example, the four choices of $u$ give the two values $i$ and
$-i$ on $t$ for the slope, each twice.

\begin{proof}[Proof of the hierarchy in Theorem~\ref{main:hierarchy}]
Theorem~\ref{main:height} identifies the endpoints. Starting with the
nonpivotal category of \cite[Theorem~1.1]{LZ}, the tower realizes
every finite height, proving strictness. At any height, including
infinity, taking Deligne products with the spherical categories
$\vct_{\cyc m}$ for $m=1,2,\ldots$ preserves height by
Corollary~\ref{prod} and gives pairwise distinct ranks.
We prove the assertion about a common rank and grading group in
Section~\ref{sec:fixed}.
\end{proof}

\section{Realization of marked grading groups}\label{sec:real}

In Section~\ref{sec:roots} a cyclic group kept track of the powers
of a root of the sign. For a general group $\Gamma$, choose a central
element $c$ with $c^2=1$ and identify its degree line with the sign.
We first explain how to recover the sphericalization after this
identification. This will allow us to read off the entire marked group.

\subsection{Recognizing a sphericalization}
An object of the Drinfeld center $Z(\T)$ is an object $b$ of $\T$
with a half-braiding, a natural family of isomorphisms
$\sigma_b(Y):b\otimes Y\to Y\otimes b$ compatible with tensor
products in $Y$. We call such a pair a central object and write
$c_{b,b}=\sigma_b(b)$ for its self-braiding. If $L$ is a commutative
separable algebra in $Z(\T)$, we use $\T_L$ for right modules over the
underlying algebra, with left action $\rho_M\sigma_L(M)$ on a right
module $(M,\rho_M)$. The tensor product $M\otimes_L N$ identifies
the right action of $L$ on $M$ with this left action on $N$.
The unit is $L$ itself, and the free module on $Y$ is $QY=Y\otimes L$.
The free module functor $Q$ is strong monoidal
\cite[Remark~3.19]{DMNO}.
We assume the underlying algebra is connected, so the tensor unit of
$\T_L$ is simple \cite[\S3.7]{DMNO}.

The case of interest is $L=\one\oplus b$, where $b$ plays the role of
the sign. Since $b\otimes L\simeq L$ as right modules, $Q$ identifies
$Y$ and $Y\otimes b$. This is the sense in which $\T_L$ is a quotient.
The next lemma shows when sphericalization recovers the two objects
as the two lifts of their common image.

\Needspace{8\baselineskip}
\begin{lemma}[Recognition of the sphericalization]\label{recognition}
Let $\T$ be spherical, and let $b$ be a central invertible object such
that $b^{\otimes2}\simeq\one$ in $Z(\T)$, $c_{b,b}=1$, and
$d_\T(b)=-1$. Let $L=\one\oplus b$ be the regular algebra of the
resulting central copy of $\operatorname{Rep}(\cyc2)$. For the free module functor
$Q:\T\to\E=\T_L$, there is a spherical tensor
equivalence
\[
         \T\xrightarrow{\ \sim\ }\widetilde{\E}
          \quad\text{over }\E,\qquad b\longmapsto\eps_{\E}.
\]
\end{lemma}

\begin{proof}
The order and self-braiding of $b$ imply that it generates a symmetric
subcategory braided equivalent to $\operatorname{Rep}(\cyc2)$.
Its regular algebra is the function algebra on $\cyc2$ with the
translation action, which decomposes as $\one\oplus b$. Since $d(b)=-1$, the
underlying object of $b$ is nontrivial, so $L$ is connected in $\T$.
For a simple $Y$, one cannot have $Y\otimes b\simeq Y$ since $d(Y)\ne0$.
For all $X,Y$, adjunction gives
\begin{equation}\label{orbithom}
 \Hom_\E(QX,QY)\cong
 \Hom_\T(X,Y)\oplus\Hom_\T(X,Y\otimes b).
\end{equation}
Thus $Q$ maps simples to simples, with precisely the pairs $Y,Y\otimes b$
as fibers. Every simple is reached since separability makes every
module a summand of a free one.

Let $p$ denote the spherical pivot on $\T$. Transport $Q(p_Y)$ using
the double-dual comparison of $Q$ and call the resulting map
$\phi_Y:QY\to(QY)^{**}$. For simple $Y$ the two contractions of
$\phi_Y$ and $\phi_Y^{-1}$ determining the right and left dimensions
are both $d_\T(Y)$, since a strong tensor functor preserves these
scalar contractions. To check the Radford condition, choose any
spherical lift $(QY,\psi)$ in $\widetilde\E$. Write $\phi_Y=t\psi$.
The contractions are $t\,d(QY,\psi)$ and $t^{-1}d(QY,\psi)$.
Equality forces $t^2=1$. Hence
$\phi_Y^{**}\phi_Y=\delta_{QY}$. This comparison avoids any assumption
that $Q$ preserves the Radford isomorphism.

By additivity the same identity holds on all objects. Naturality and
monoidality give a tensor functor $Y\mapsto(QY,\phi_Y)$ preserving the
specified pivots. Each pair over a simple of $\E$ has opposite nonzero
dimensions and therefore maps to the two distinct lifts. This bijection
on simple classes gives an equivalence by semisimplicity and
$\CC$-linearity. Since $Qb\simeq\one$, its lift of dimension $-1$
is precisely $\eps_\E$.
\end{proof}

\subsection{Diagonal condensation}
Let $\F$ be any fusion category. Denote its marked grading group by
$(G_\F,z_\F)$. For a finite group $\Gamma$ and a central element $c$
with $c^2=1$, let $\vct_\Gamma$ be the category of finite-dimensional
$\Gamma$-graded vector spaces with trivial associator and positive
spherical structure. Write $\ell_g$ for the one-dimensional object
in degree $g$. Centrality of $c$ gives $\ell_c$ the ordinary
interchange as a half-braiding. Put
\begin{equation}\label{construction}
 \T=\widetilde\F\boxtimes\vct_\Gamma,\qquad
 b=\eps_\F\boxtimes\ell_c,\qquad
 \C_\F(\Gamma,c)=\T_{\one\oplus b}.
\end{equation}

\begin{proof}[Proof of Theorem~\ref{main:realization}]
The central object $b$ has dimension $-1$, trivial self-braiding
and square $\one$. By Lemma~\ref{recognition} the sphericalization
is $\T$ with sign $b$, so the rank of the quotient is
$\rk(\T)/2=|\Gamma|\rk(\F)$. Moreover $\univ(\T)=G_\F\times\Gamma$.
Indeed $X\boxtimes\one$ and $\one\boxtimes\ell_g$ commute up to
isomorphism and their products exhaust the simples, giving inverse
maps by the grading presentation. The degree of $b$ is $(z_\F,c)$.
Proposition~\ref{quot} gives the ordinary grading group
\[
  \univ(\C_\F(\Gamma,c))
      \simeq (G_\F\times\Gamma)/\langle(z_\F,c)\rangle .
\]
After abelianization, divisibility by $2^r$ holds exactly when it
holds in both coordinates. This gives the asserted minimum.

For the last assertion, observe that for any fusion category $\E$,
\begin{equation}\label{trivialmark}
 \univ(\widetilde\E)=1
 \quad\Longleftrightarrow\quad
 \univ(\E)=1\ \text{ and }\ \Piv(\E)=\varnothing .
\end{equation}
The forward implication follows from Propositions~\ref{quot}
and~\ref{char}. Conversely, if $\univ(\E)=1$, the grading group of
$\widetilde\E$ is generated by the sign degree and has order at most
two. Order two would give a character detecting the sign and hence
a pivot.
Applying \eqref{trivialmark} to $\F$ gives $G_\F=1$ under the
stated hypotheses.
\end{proof}

\subsection{Simple objects and fusion rules}\label{sec:rules}
For each simple $X$ of $\F$, choose one lift $X_+$, with
$\one_+=\one$, and put $X_-=\eps_\F\otimes X_+$. The signs record
these choices. By \eqref{orbithom}, the simple objects of the quotient
are indexed by the pairs
\[
 (X_s,g)\sim(X_{-s},gc),\qquad s\in\{+,-\},\quad g\in\Gamma.
\]
Write $(X,g)$ for the free module $Q(X_+\boxtimes\ell_g)$. Each
simple occurs once in this list. The index $g$ labels a chosen
representative of a pair. Its image need not give a $\Gamma$-grading
of the quotient.

Suppose the lifted fusion rules are
\[
 X_+\otimes Y_+\simeq
 \bigoplus_{Z\in\Irr(\F)}
 \left(N_{XY}^{Z,+} Z_+\oplus N_{XY}^{Z,-} Z_-\right).
\]
Since $Q$ is monoidal and $Q(Z_-\boxtimes\ell_k)\simeq (Z,kc)$,
the fusion rules of $\C_\F(\Gamma,c)$ are
\begin{equation}\label{fusionrule}
 \boxed{\displaystyle
 (X,g)\otimes(Y,h)\simeq
 \bigoplus_{Z\in\Irr(\F)}
 \left(N_{XY}^{Z,+}(Z,gh)\oplus N_{XY}^{Z,-}(Z,ghc)\right).}
\end{equation}
Thus every negative output shifts the label by $c$. For $c=1$
the two multiplicities add, giving the fusion rules of
$\F\boxtimes\vct_\Gamma$. Formula~\eqref{fusionrule} determines the
multiplicities. The associator comes from the module construction
in \eqref{construction}.

For the trivial group we recover the input category itself,
\[
                       \C_\F(1,1)\simeq\F .
\]
Indeed an \emph{equivariantization} equips objects with compatible
isomorphisms to their translates under a group action. For the
double-dual action of $\cyc2$, the isomorphism is the choice of
$\phi:X\to X^{**}$, and compatibility with the square of the generator
is the equation $\phi^{**}\phi=\delta_X$ of Section~\ref{sec:lifts}.
Thus the equivariantization is $\widetilde\F$, with $\eps_\F$ the
sign representation. Taking modules over the regular algebra
$\one\oplus\eps_\F$ reverses this operation
\cite[Theorem~4.18 and \S4.2.4]{DGNO}.

\subsection{The cyclic case}
The construction of Section~\ref{sec:roots} is the special case in
which the marked element is the unique involution of a cyclic group.

\begin{prop}\label{cyclicquot}
For every $N\ge1$ there is a tensor equivalence
\[
   \PP_N(\F)\simeq\C_\F(\cyc{2N},N).
\]
\end{prop}

\begin{proof}
On the category $\T$ of \eqref{construction} with $\Gamma=\cyc{2N}$,
put $\xi=\exp(\pi i/N)$ and consider the tensor functor
\[
 J:\T\longrightarrow\PP_N(\F),\qquad
 (X,\phi)\boxtimes\ell_k\longmapsto (X,\xi^k\phi).
\]
Since $\xi^N=-1$, we have $J(b)\simeq\one$ and its interchange with
$J(Y)$ is the unit interchange. Choose this identification compatibly
with $b^2\simeq\one$, rescaling it if necessary. It gives an algebra
map $\alpha:J(L)\to\one$ for $L=\one\oplus b$.

For clarity, the induced functor sends $QX$ to $JX$. Under the
adjunction $\Hom_{\T_L}(QX,QY)\simeq\Hom_\T(X,Y\otimes L)$ it sends $f$ to
$(\id_{JY}\otimes\alpha)J(f)$. Composition uses multiplication in
$L$, and the tensor product also moves $L$ past the next factor by its
half-braiding. The algebra map and the unit interchange just described
preserve these operations. This defines a tensor functor on free modules,
and every module is isomorphic to a free one by Lemma~\ref{recognition}.
Two simple objects have isomorphic images under $J$ exactly when they
differ by tensoring with $b$ or are already isomorphic. Thus the induced
functor is bijective on simple classes and is an equivalence.
\end{proof}

The involution $N$ in $\cyc{2N}$ has $2$-height $v_2(N)$.
Theorem~\ref{main:realization} therefore recovers the formula in Proposition~\ref{roots}.

\subsection{Realization from the rank-48 example}
The following observation will also be useful for recognizing other
inputs to Theorem~\ref{main:realization}.

\begin{lemma}\label{perfect}
If $\Inv(Z(\F))=1$ and $\rk(\F)<60$, then $\univ(\F)=1$.
\end{lemma}

\begin{proof}
A tensor automorphism of $\mathrm{Id}_\F$ gives a half-braiding
on $\one$ \cite[Theorem~5.4]{Shi}. The resulting central object is
invertible, and two such objects can be isomorphic only if their
half-braidings agree. Hence every character of $\univ(\F)$ is trivial.
The group is therefore perfect, meaning that it equals its commutator
subgroup. A nontrivial finite perfect group has a nonabelian simple
quotient, of order at least $60$. But $|\univ(\F)|\le\rk(\F)<60$
by Section~\ref{sec:components}.
\end{proof}

\begin{prop}\label{seed}
For the fusion category $\F$ of \cite[Theorem~1.1]{LZ} we have
\[
 \rk(\F)=48,\qquad h(\F)=\infty,\qquad
 \univ(\F)=\univ(\widetilde\F)=1 .
\]
\end{prop}

\begin{proof}
Lin and Zheng prove that $\F$ has rank $48$ and no pivot
\cite[Theorem~1.1]{LZ}. Its center is braided equivalent to their
ambient modular category \cite[proof of Proposition~2.1]{LZ},
which has no nontrivial invertible objects
\cite[proof of Lemma~3.1]{LZ}. Lemma~\ref{perfect} gives
$\univ(\F)=1$, and \eqref{trivialmark} gives
$\univ(\widetilde\F)=1$.
\end{proof}

\begin{proof}[Proof of Corollary~\ref{rank48}]
Apply Theorem~\ref{main:realization} to the category in Proposition~\ref{seed}.
In the cyclic case the characters detecting $2^r$ are precisely the
odd powers of a faithful character. Each has order $2^{r+1}$, so the
claim follows from Theorem~\ref{main:height}.
\end{proof}

For the rest of the paper write $\C(\Gamma,c)$ for
$\C_\F(\Gamma,c)$ with this particular $\F$. For example,
$\C(1,1)\simeq\F$ is the height-$\infty$ example of \cite{LZ}.
The argument above uses their nonpivotality result directly.
In Section~\ref{sec:LZdata} we will also derive the obstruction
from their algebra data.

\begin{cor}\label{allExt}
Every short exact sequence of finite abelian groups with specified
kernel $\cyc2$ occurs as \eqref{ext}. Every finite height occurs in
a category for which $\exp(\univ(\C)_{\ab})=2^{h(\C)}$.
\end{cor}

\begin{proof}
In Corollary~\ref{rank48} take $\Gamma$ to be the middle group
and $c$ the image of the nonzero kernel element. For the second
assertion take the cyclic examples.
\end{proof}

\subsection{Removing the initial grading}\label{sec:erase}
The root tower realizes every finite height from any nonpivotal
category $\F$. To prescribe the whole marked group using
Theorem~\ref{main:realization}, we also need to eliminate the factor
$G_\F$. The next lemma does this without losing the sign.

\begin{lemma}\label{permutation}
If there exists a nonpivotal fusion category, then there exists a
fusion category $\E$ with $\univ(\widetilde\E)=1$.
\end{lemma}

\noindent\emph{Idea of the proof.}
Put $\D=\widetilde\F$ and $G=\univ(\D)$. We want to keep a central
sign of dimension $-1$ while making all gradings trivial. Permuting
the factors of $\D^{\boxtimes3}$ leaves one obvious grading intact,
the total abelian degree
\[
    G^3\longrightarrow G_{\ab},\qquad
    (g_1,g_2,g_3)\longmapsto[g_1]+[g_2]+[g_3].
\]
We first restrict to its kernel $L$. The diagonal sign survives
because nonpivotality gives $[\deg\eps_\F]=0$.

Why three factors? The diagonal sign has dimension $(-1)^n$ in
$n$ factors, so $n$ must be odd. Three positions also allow us to
compare the triples $d_{ij}(g)$ with $g$ in position $i$, $g^{-1}$
in position $j$, and $1$ elsewhere. Under a permutation-invariant
homomorphism they have a common image $x$ for fixed $g$. Then
\[
 d_{12}(g)d_{23}(g)=d_{13}(g)
 \quad\Longrightarrow\quad x^2=x
 \quad\Longrightarrow\quad x=1 .
\]
These triples generate $L$. The key step is to show that a grading
of the equivariantization by $S_3$ yields such a homomorphism.
We can then condense the diagonal sign and apply
Lemma~\ref{recognition}.

\begin{proof}
Let $\F$ be nonpivotal, $\D=\widetilde\F$, $G=\univ(\D)$ and
$z=\deg\eps_\F$. By Theorem~\ref{main:height}, $z\in[G,G]$.
The kernel $L$ of the total abelian degree above is Liedtke's
group $\mathcal K(G,3)$
\cite[Definition~1.1]{Liedtke}. Let $\T$ be the fusion subcategory
of $\D^{\boxtimes3}$ formed by
the components of degrees in $L$. The symmetric group $S_3$ permutes
the three factors and preserves $\T$. Form the equivariantization
$\mathcal S=\T^{S_3}$. Its objects are objects $X$ of $\T$ with
isomorphisms $u_\sigma:\sigma X\to X$ satisfying
$u_{\sigma\tau}=u_\sigma\circ\sigma(u_\tau)$, with the canonical
identifications understood \cite[\S4]{DGNO}. Since permutations
preserve the product spherical structure, it induces a spherical
structure on $\mathcal S$.

\smallskip
\noindent\emph{The universal grading of $\T$.}
The $L$-grading is faithful. We claim that its neutral component is
$\T_{\ad}$. One inclusion follows from
$\T_{\ad}\subseteq(\D_{\ad})^{\boxtimes3}$. For the reverse inclusion,
take a simple $X$ of $\D$. The object $X\boxtimes X^*\boxtimes\one$
lies in $\T$, and its product with its dual contains
$(X\otimes X^*)\boxtimes\one\boxtimes\one$ as a summand. Applying
permutations gives all the generators of $(\D_{\ad})^{\boxtimes3}$.
The test in Section~\ref{sec:components} now gives $\univ(\T)=L$.

\smallskip
\noindent\emph{Gradings after equivariantization.}
Consider any group grading of $\mathcal S$, with degree group $K$.
The copy of $\operatorname{Rep}(S_3)$ on sums of the unit is neutral.
Indeed the tensor square of the two-dimensional irreducible
representation contains all three irreducibles, including the unit.

Write $U:\mathcal S\to\T$ for the forgetful functor. Its two-sided
adjoint $I$ has underlying object $UI(X)=\bigoplus_{\sigma\in S_3}
\sigma X$ with the summands permuted \cite[Lemma~4.6]{DGNO}.
For simple $X\in\T$, choose a simple summand $Y$ of $I(X)$. By
adjunction $X$ is a summand of $UY$, so $I(X)$ is a summand of
\[
                  I(UY)\simeq I(\one)\otimes Y .
\]
The isomorphism uses the equivariant structure of $Y$ on each summand.
Since $I(\one)$ is the regular representation, the right side is
homogeneous. Hence $I(X)$ has a well-defined degree. The diagonal
summands indexed by $(\sigma,\sigma)$ in $I(X)\otimes I(X')$ form
$I(X\otimes X')$. Thus $X\mapsto\deg I(X)$ respects the fusion
relations and defines a homomorphism $p:L\to K$. It is invariant
under permutations because $I(\sigma X)\simeq I(X)$.

\smallskip
\noindent\emph{The permutation-invariant quotient.}
The triples $d_{ij}(g)$ defined above generate $L$.
Indeed their images generate the kernel of summation in $(G_{\ab})^3$,
and the identity
\[
          [d_{12}(g),d_{13}(h)]=([g,h],1,1)
\]
and its permutations supply $[G,G]^3$
\cite[proof of Proposition~1.2]{Liedtke}.
For fixed $g$, permutation invariance makes all $p(d_{ij}(g))$
equal. But $d_{12}(g)d_{23}(g)=d_{13}(g)$, so their common image is
the identity. Therefore $p$ is trivial. Every simple of $\mathcal S$
occurs in some $I(X)$ by adjunction, proving $\univ(\mathcal S)=1$.

\smallskip
\noindent\emph{The sign.}
The object $b=\eps_\F\boxtimes\eps_\F\boxtimes\eps_\F$ lies in $\T$
since $[z]=0$. Give it the canonical permutation isomorphisms.
The three identical half-braidings and the three identifications
$\eps_\F^2\simeq\one$ are compatible with permutations. They make
$b$ central in $\mathcal S$ with trivial self-braiding and central
square isomorphic to the unit. Its dimension is $(-1)^3=-1$.
Lemma~\ref{recognition} now gives
$\E=\mathcal S_{\one\oplus b}$ with $\widetilde\E\simeq\mathcal S$,
as required.
\end{proof}

\begin{theorem}[Universality from a single counterexample]\label{universality}
The following are equivalent.
\begin{enumerate}
\item[\textup{(i)}] There exists a fusion category without a pivot.
\item[\textup{(ii)}] There is a positive integer $d$ such that for every
finite group $\Gamma$ and every $c\in Z(\Gamma)$ with $c^2=1$, there
is a fusion category of rank $d|\Gamma|$ with marked grading group
$(\Gamma,c)$ and ordinary universal grading group
$\Gamma/\langle c\rangle$.
\end{enumerate}
More precisely, a given $d$ works in \textup{(ii)} if and only if
there exists a nonpivotal fusion category of rank $d$ with trivial
universal grading group.
\end{theorem}

\begin{proof}
Given \textup{(i)}, apply Theorem~\ref{main:realization} to $\E$ from
Lemma~\ref{permutation} with $d=\rk(\E)$. Conversely, taking $\Gamma=1$
in \textup{(ii)} gives the required rank-$d$ category by
\eqref{trivialmark}. Theorem~\ref{main:realization} shows that any such $d$ works.
\end{proof}

\Needspace{13\baselineskip}
\section{Examples and consequences}\label{sec:examples}

The cyclic examples make the sign divisible by successively higher
powers of two. A nonabelian group offers another possibility. The
sign can remain nontrivial in the grading group while vanishing
under every character.

\subsection{A nontrivial sign in the commutator subgroup}
For a pivot to exist, the pivotal operators on fusion spaces must
all be scalar \cite[Lemma~5.7]{Bartlett}. Bartlett calls this
condition \emph{orientability} \cite[Definition~5.6]{Bartlett}.
The quaternion group gives a counterexample to the converse.

\begin{cor}\label{orientable}
The rank-$384$ category $\C(Q_8,-1)$ is orientable and admits
no pivotal structure.
\end{cor}

\begin{proof}
In $Q_8=\{\pm1,\pm i,\pm j,\pm k\}$ the central element $-1$ is the
commutator $[i,j]$. Hence the rank-$384$ category $\C(Q_8,-1)$ is
nonpivotal, with ordinary universal grading group $(\cyc2)^2$.
The degree of the sign in $Q_8$ is nontrivial, but its image in the
abelianization is zero. For any two fixed simple lifts
$Y,Z$, their product is homogeneous, so it cannot contain both lifts
of a given simple. Indeed the degrees of those lifts differ by $-1\in Q_8$.
On the fusion space $\Hom(X,FY\otimes FZ)$, Bartlett's pivotal
operator is an involution. Its two eigenspaces correspond, up to
interchanging signs, to the two lifts of $X$ in $Y\otimes Z$
\cite[Lemma~5.14]{Bartlett}. At most one eigenspace is nonzero,
so every pivotal operator is scalar.
\end{proof}

The same argument applies to every nontrivial central involution
$c\in[\Gamma,\Gamma]$.

The role of the input category can be seen by comparison with the
pointed extension problems of \cite[Example~6.16(ii)--(iii)]{CJN}.
There one fixes the nontrivial sign character on the central subgroup
of order two and asks whether it extends to $Q_8$ or $\cyc4$.
Here the restriction is forced. If $c\ne1$, the two factors of
$\widetilde\F\boxtimes\vct_\Gamma$ embed separately in the quotient
by \eqref{orbithom}, and the objects $\eps_\F$ and $\ell_c$ become
isomorphic there. The first factor has a unique pivot by
Proposition~\ref{seed}, so every pivot on the quotient must give $\ell_c$
dimension $-1$. The obstruction therefore applies to all pivots on
the quotient.

\subsection{Fixed rank and fixed ordinary grading group}\label{sec:fixed}

\begin{cor}[Simultaneous realization at fixed rank]\label{fixed}
For every $R\geq1$ there are fusion categories of heights
$0,1,\ldots,R,\infty$, all of rank $96|K_R|$ and with the same
universal grading group
\[
 K_R=\cyc2\times\prod_{i=1}^R\cyc{2^i}.
\]
These are exactly the heights possible with this grading group.
\end{cor}

\begin{proof}
We construct groups of order $2|K_R|$ with a marked central involution
whose quotient is $K_R$. For height zero take $K_R\times\cyc2$ with
the last factor marked. For $1\le r\le R$, replace the cyclic factor
of order $2^r$ in the product by one of order $2^{r+1}$ and mark
its involution. For infinite height replace the first two order-two
factors by $Q_8$ and mark $-1$. Theorem~\ref{main:height} and Corollary~\ref{rank48} give
the stated heights and ranks. Proposition~\ref{pullback} rules out
any larger finite height since $\exp(K_R)=2^R$.
\end{proof}

For $R=1$ the three groups are $(\cyc2)^3$, $\cyc4\times\cyc2$
and $Q_8$, with the markings in Section~\ref{sec:introreal}. Their
quotients by the sign are all $(\cyc2)^2$, and the three ranks are
$384$.

\begin{proof}[Completion of the proof of Theorem~\ref{main:hierarchy}]
Given a finite list of heights, choose $R\ge1$ at least as large as
every finite entry. Corollary~\ref{fixed} realizes the entire list at
rank $96|K_R|$ with universal grading group $K_R$. This is the
remaining assertion of Theorem~\ref{main:hierarchy}.
\end{proof}

\clearpage
\part{Pivotal height from modular data}\label{part:modular}

\section{Sphericalization by condensation}\label{sec:cond}

In Section~\ref{sec:real} we started with a spherical category and
formed a quotient by a sign. We now reverse the problem. Given the
fusion category $\D_A$ of right modules over a connected \'etale
algebra, we seek a spherical category and a sign that recover
$\D_A$ as their quotient. When the twist on $A$ is nontrivial,
the $+1$ and $-1$ eigenspaces provide both pieces of information.

\subsection{Conventions for modular categories and modules}
Let $\D$ be a modular category, that is, a nondegenerate braided fusion
category with a ribbon structure. Write $c$ for the braiding, $j$ for
the ribbon pivot and $\theta$ for the twist. Nondegeneracy means
that the unit is the only simple whose double braiding
$c_{Y,X}c_{X,Y}$ with every object is trivial. We use the $S$-matrix
of traces of these double braidings, up to a common nonzero scalar.
We impose no positivity condition on the dimensions for $j$.

A connected \'etale algebra $A$ in $\D$ is a commutative separable
algebra with $\Hom_\D(\one,A)=\CC\eta$, where $\eta$ is the unit.
Separability means that multiplication admits a bimodule section.
The algebra is \emph{Lagrangian} if $\FP(A)^2=\FP(\D)$.
Here the Frobenius--Perron dimension $\FP(X)$ is the spectral radius
of the fusion matrix of $X$, and $\FP(\D)$ is the sum of its simple
objects' squared Frobenius--Perron dimensions. We impose no condition
on $\theta_A$, even for Lagrangian $A$.

To form tensor products over $A$, we need a left action on each
right module $(M,\rho_M)$. The braiding gives two ways to move $A$
past $M$ before applying $\rho_M$, giving the maps
\[
       \rho_M c_{M,A}^{-1},\quad \rho_M c_{A,M}
                  \ \colon A\otimes M\longrightarrow M .
\]
We use the first for the tensor product in $\D_A$. A module is
\emph{local} if the two maps agree, or equivalently if
$\rho_M c_{A,M}c_{M,A}=\rho_M$. For local modules the braiding
descends to the tensor product over $A$. They form the braided
subcategory $\D_A^0$ of the full module category $\D_A$.

\subsection{The twist and the trace}
Write $m$ for multiplication and choose $\pi:A\to\one$ with
$\pi\eta=1$. The form $q=\pi m$ is nondegenerate
\cite[Remark~3.4]{DMNO}. Balancing and $mc_{A,A}=m$ imply that
$t=\theta_A$ is an algebra automorphism. It preserves $q$ by
naturality. Here balancing is the identity
$\theta_{X\otimes Y}=c_{Y,X}c_{X,Y}(\theta_X\otimes\theta_Y)$.
Each simple summand $X$ pairs with a copy of $X^*$,
so $\theta_X\theta_{X^*}=1$. Ribbon duality makes the scalars equal.
Consequently $t^2=\id_A$.

The resulting sign decomposition occurs in the proof of the
trivial-twist lemma for the positive spherical structure in the
pseudo-unitary case \cite[Lemma~2.2.4]{Sch}. We will need the case in
which the negative summand survives. The following trace computation
also supplies the dimension test used in Section~\ref{sec:lift}.
For related identities involving the Nakayama automorphism see
\cite[Lemmas~2.4--2.6]{SY}.

\begin{lemma}\label{dim}
For any algebra automorphism $u$ of $A$,
\[
 \operatorname{tr}_j(u)\ne0
       \quad\Longleftrightarrow\quad \theta_A u=\id_A .
\]
In particular $d_j(A)\ne0$ if and only if $\theta_A=\id_A$.
\end{lemma}

\begin{proof}
Compose a bimodule section of $m$ with $\eta$ to obtain a
separability element $w:\one\to A\otimes A$. Thus $mw=\eta$
and
\begin{equation}\label{separation}
        (m\otimes\id)(\id\otimes w)
             =(\id\otimes m)(w\otimes\id).
\end{equation}
For any algebra automorphism $v$ write
$m(v\otimes\id)w=\lambda_v\eta$ by connectedness. Postcomposing
\eqref{separation} with $m(v\otimes\id)$ gives
$\lambda_v v=\lambda_v\id_A$ by associativity. Hence $\lambda_v=0$
for $v\ne\id_A$, whereas $\lambda_{\id_A}=1$.

Let $w_q:\one\to A\otimes A$ be the coevaluation for the
nondegenerate pairing $q$. Invariance of $q$
identifies the space of maps $s:\one\to A\otimes A$ satisfying
\eqref{separation} in place of $w$ with the endomorphisms of the
regular left module. The correspondence and its inverse are
\[
 s\longmapsto(\id\otimes q)(s\otimes\id),
 \qquad f\longmapsto(f\otimes\id)w_q .
\]
Indeed contraction of \eqref{separation} with $q$ says precisely that
the first map is left linear. The endomorphism space is one-dimensional
by connectedness. Since $w_q$ corresponds to the identity, it is a
nonzero multiple of $w$. Using $q$ as evaluation, the ribbon trace is
\[
 \operatorname{tr}_j(u)
 =q\,c_{A,A}((\theta_Au)\otimes\id)w_q
 =q((\theta_Au)\otimes\id)w_q .
\]
The last expression is the same nonzero multiple of
$\lambda_{\theta_Au}$.
\end{proof}

\subsection{Passing to the even algebra}
Write $A=B\oplus P$ for the $+1$ and $-1$ eigenspaces of $\theta_A$.
We call $B$ the even part and $P$ the odd part. Since $\theta_A$
preserves multiplication, two odd factors have even product, and
multiplication by $B$ preserves each part. Thus $B$ is a subalgebra
and $P$ a $B$-module. If $P=0$, then $B=A$.

Suppose $P\ne0$. In the category of $B$-modules, $B$ becomes the tensor unit. The
decomposition $A=B\oplus P$ therefore takes the form $\one\oplus e$.
The key point is to show that odd multiplication identifies
$e\otimes_B e$ with the unit. This will make $e$ a candidate for
the sign in Lemma~\ref{recognition}.

\begin{lemma}\label{even}
The algebra $B$ is connected \'etale. If $P\ne0$, then $A$ defines a
connected \'etale algebra $\overline A=\one_{\R}\oplus e$ in
$\R=\D_B^0$, with $e=P$ as a $B$-module. Moreover
\[
 e\otimes_B e\simeq\one_{\R},\qquad c_{e,e}=\id,\qquad
 \FP(B)=\tfrac12\FP(A),\qquad \FP(\R)=4\FP(\D_A^0).
\]
\end{lemma}

\begin{proof}
Assume $P\ne0$. The multiplication respects the signs and the unit is
even, so $B$ is commutative and connected. Average the separability
element $w$ under $t\otimes t$ to obtain $w=w_{++}+w_{--}$.
Since $\lambda_t=0$ in the preceding proof, we have
$m(w_{++}-w_{--})=0$ and $m(w_{++}+w_{--})=\eta$.
Restricting \eqref{separation} to $B$ and projecting to $B\otimes B$
now shows that $2w_{++}$ is a separability element for $B$.

The multiplication on $A$ factors through $A\otimes_B A$ by
associativity, and the inclusion $B\to A$ serves as the new unit.
The algebra-over-algebra correspondence \cite[Proposition~3.16]{DMNO}
gives the resulting connected \'etale algebra $\overline A$ in $\R$.
Write $v:e\otimes_B e\to\one_\R$ for odd
multiplication. The nondegenerate pairing lemma for $\overline A$
implies that $v$ is nondegenerate since the even and odd parts are
orthogonal. Let $w'$ be its coevaluation and suppress subscripts
$B$. On three odd factors associativity reads
$v\otimes\id_e=\id_e\otimes v$. Hence
\[
 \id_{e\otimes e}
 =(\id_e\otimes v\otimes\id_e)(w'\otimes\id_e\otimes\id_e)
 =w'v .
\]
Since $v$ is nonzero with simple target, it is an isomorphism.
Connectedness excludes $e\simeq\one$ and commutativity gives $c_{e,e}=1$.
The dimension ratios for modules \cite[\S3.3 and Corollary~3.32]{DMNO}
now give
\[
  2=\FP_{\R}(\overline A)=\frac{\FP_\D(A)}{\FP_\D(B)},\qquad
  \FP(\R)=\frac{\FP(\D)}{\FP(B)^2}=4\FP(\D_A^0).
\]
\end{proof}

\subsection{Recovering the sphericalization}
Put $\T=\D_B$, write $U:\T\to\D$ for the forgetful functor and
$F_B(X)=X\otimes B$ for the free module. Since $\theta_B=\id_B$,
Lemma~\ref{dim} gives $d_j(B)\ne0$. The induced pivot on $\T$ is
spherical, and $\R=\D_B^0$ is ribbon. More precisely,
\begin{equation}\label{dims}
 d_{\T}(M)=\frac{d_j(UM)}{d_j(B)}\quad(M\in\T),\qquad
 \theta^{\R}_M=\theta_{UM}\quad(M\in\R)
\end{equation}
by \cite[Theorems~1.17--1.18 and Remark~1.19]{KO}.
To match the left-module convention of \cite[Theorem~1.5]{KO},
use the reverse braiding on $\D$ and the left action
$\rho_M c_{M,B}^{-1}$. This gives the same balanced tensor product.
Reversal preserves spherical dimensions, and reversing the local
ribbon structure back gives the twist in \eqref{dims}.
For the general construction of a module pivot from a pivotal twist
trivial on the algebra, see \cite[Theorems~4.3 and~5.21]{SY}.

If $P=0$, this already gives a spherical structure on $\C=\D_A$.
Its sphericalization is tensor equivalent to
$\C\boxtimes\vct_{\cyc2}$ by taking the two signs of this pivot.
In this case $\T=\C$, and $\R\simeq\vct$ when $A$ is Lagrangian.

\begin{prop}\label{bridge}
Suppose $P\ne0$ and put $\C=\D_A$. Then
\[
  (\T,e)\simeq(\SphC,\eps),\qquad
  Z(\SphC)\simeq\D\boxtimes\R^{\rev}.
\]
The first equivalence is spherical and the second is braided.
Here $\R^{\rev}$ has braiding $c^{\rev}_{X,Y}=c_{Y,X}^{-1}$.
\end{prop}

\begin{proof}
Since $\theta_A\ne\id_A$ and $\theta_B=\id_B$, Lemma~\ref{dim}
gives $d_j(A)=0$ and $d_j(B)\ne0$. As $Ue=P$, equation~\eqref{dims}
gives $\theta_e=-1$ and
\[
 d_\T(e)=\frac{d_j(P)}{d_j(B)}
        =\frac{d_j(A)-d_j(B)}{d_j(B)}=-1.
\]

Recall the braided equivalence
\begin{equation}\label{centerfactor}
        Z(\T)\simeq \D\boxtimes\R^{\rev}
\end{equation}
of \cite[Corollary~3.30]{DMNO}. To specify its conventions, place $B$
in the second factor of $Z(\D)\simeq\D\boxtimes\D^{\rev}$.
Its half-braiding with $M$ is $c_{M,B}^{-1}$. Schauenburg's
equivalence \cite[Theorem~3.20]{DMNO}, \cite[(5.2)]{SY} identifies
the center of the module category with the local modules over this
central algebra, giving \eqref{centerfactor}. The first factor forgets
to $F_B$, and the second to the inclusion of local modules. A local
module $N$ has half-braiding with $M$ induced by $c_{UM,UN}^{-1}$.

Use the second factor for the central structure on $\overline A$.
Forming modules in stages now gives a tensor equivalence
$\T_{\overline A}\simeq\D_A$. Indeed an action
$M\otimes_B A\to M$ is exactly an $A$-action extending the given
$B$-action. The half-braiding above induces the left action
$\rho_M c_{UM,A}^{-1}$, so the balanced tensor products agree.
The central object $e$ satisfies Lemma~\ref{recognition}, which
identifies $\T$ with $\SphC$ and $e$ with $\eps$. Substitution into
\eqref{centerfactor} proves the second assertion.
\end{proof}

\section{A modular criterion for pivotal height}\label{sec:lift}

Three module categories enter the computation. We seek the height
of $\C=\D_A$. If the odd part $P$ is nonzero, Proposition~\ref{bridge}
identifies the full category $\T=\D_B$ with $\SphC$ and the local
module $e=P$ in $\R=\D_B^0$ with the sign. By Theorem~\ref{main:height} we need
characters of $\T$ that act by $-1$ on $e$. A character of $\R$
alone need not extend to $\T$. If $P=0$, then $\T=\C$ is already
spherical.

We first describe the characters of $\T$ in terms of invertible
objects of $\D$. A trace calculation then turns the sign condition
into the row test of Theorem~\ref{main:modular}.

\subsection{Characters of the full module category}
Tensoring by an invertible object $g$ is an equivalence, so
$g\otimes X_i$ is simple for every simple $X_i$ of $\D$. By Schur's
lemma its double braiding is a scalar $\chi_g(X_i)$. Taking the
trace multiplies this scalar by $d_j(g)d_j(X_i)$. Dividing out
these dimensions and the common normalization of $S$ gives
\begin{equation}\label{mon}
              \chi_g(X_i)=\frac{S_{gi}S_{00}}{S_{g0}S_{0i}},
\end{equation}
where $0$ indexes the tensor unit. These scalars define a tensor
automorphism of the identity. Nondegeneracy identifies $\Inv(\D)$
with $\Aut_\otimes(\mathrm{Id}_\D)$ by $g\mapsto\chi_g$
\cite[Lemma~3.31(iii)]{DGNO}. Set
\[
 K_B=\{g\in\Inv(\D):\chi_g(B)=\id_B\},\qquad
 f:K_B\longrightarrow \Inv(\R),\quad g\longmapsto[F_B(g)] .
\]
The free module on $g$ is local precisely when $g$ centralizes $B$,
that is, when their double braiding is the identity
\cite[Lemma~3.15]{DMNO}, so $f$ is a well-defined homomorphism.

\begin{prop}\label{iso}
There is a group isomorphism
\[
 K_B\xrightarrow{\sim}\Aut_\otimes(\mathrm{Id}_\T),\qquad
 g\longmapsto\lambda^g,\qquad U(\lambda^g_M)=\chi_g(UM).
\]
Restriction to $\R$ corresponds to $f$ under the double-braiding
identification for $\R$.
\end{prop}

\begin{proof}
If $g\in K_B$, the map $\chi_g(UM)$ is $B$-linear. Monoidality passes
to the balanced tensor product, so it defines $\lambda^g$.

Conversely, let $\lambda$ be a tensor automorphism of the identity of
$\T$. For each $(M,\sigma_M)\in Z(\T)$, the map $\lambda_M$ is a
morphism in the center. Indeed, naturality at $\sigma_M(N)$ gives
\[
 \sigma_M(N)(\lambda_M\otimes\lambda_N)
       =(\lambda_N\otimes\lambda_M)\sigma_M(N).
\]
Naturality of the half-braiding in $N$ cancels $\lambda_N$. The
central lift of $F_B$ is fully faithful by \cite[Corollary~3.28]{DMNO}.
Thus there is a unique $\chi\in\Aut_\otimes(\mathrm{Id}_\D)$ with
$\lambda_{F_B(X)}=F_B(\chi_X)$. Naturality at the multiplication
$m_B:F_B(B)\to B$ gives $m_B(\chi_B\otimes\id)=m_B$. Inserting the
unit in the second factor yields $\chi_B=\id_B$. Likewise, naturality
at the action $F_B(UM)\to M$ and insertion of the unit give
$U\lambda_M=\chi_{UM}$. This proves the isomorphism.

For $M$ local, identify the underlying object of
$F_B(g)\otimes_B M$ with $g\otimes UM$. The inverse inserts the unit
of $B$ before taking the balanced quotient. Naturality at this unit
reduces double braiding with $F_B(g)$ to double braiding with $g$ on
$UM$. This gives the asserted restriction.
\end{proof}

\subsection{The row test}
The role of the twist is now explicit. A character must act by
$+1$ on the even part to define a character on $B$-modules and,
when the odd part is present, by $-1$ there to detect the sign.
Together these conditions ask that the character cancel the twist
on every summand of $A$.

\begin{proof}[Proof of Theorem~\ref{main:modular}]
First suppose $\theta_A\ne\id_A$. By Propositions~\ref{bridge},
\ref{iso} and~\ref{char}, pivots on $\C$ correspond precisely to
$g\in K_B$ with $\lambda^g_e=-1$. Since $Ue=P$, this says
$\chi_g(B)=\id_B$ and $\chi_g(P)=-\id_P$. Equivalently,
\begin{equation}\label{twisttest}
   \chi_g(A)\theta_A=\id_A,\qquad\text{or}\qquad
   \chi_g(X_i)\theta_{X_i}=1\ \text{ whenever }n_i>0 .
\end{equation}
The slope order is $\ord(g^2)$ by the two character identifications.
If instead $\theta_A=\id_A$, the category $\D_A$ is spherical by \eqref{dims} and the
unit satisfies \eqref{twisttest}. The same minimum formula holds.

For either twist, \eqref{mon} gives
\begin{equation}\label{Srow}
    \frac{(Sn)_g}{S_{g0}}
       =\sum_i n_i d_j(X_i)\chi_g(X_i)
       =\operatorname{tr}_j(\chi_g(A)).
\end{equation}
The map $\chi_g(A)$ is an algebra automorphism by naturality and
monoidality. Lemma~\ref{dim} identifies \eqref{twisttest} with
$(Sn)_g\ne0$. Taking the minimum and applying Theorem~\ref{main:height}
proves the formula. Proposition~\ref{bridge} and Lemma~\ref{even}
give the remaining assertions since $\FP(\D_A^0)=1$ for Lagrangian $A$.
\end{proof}

In particular, no multiplication constants are needed for this test
once the existence of the algebra is known. A multiplicity vector by
itself does not certify existence. The invertible labels and their
orders can be obtained from the fusion rules by the Verlinde formula.

\Needspace{26\baselineskip}
\subsubsection*{The toric code with a modified ribbon structure}\label{ex:toric}
Consider $\D=Z(\vct_{\cyc2})$. A simple object $(a,\lambda)$
is a line of degree $a\in\cyc2$ whose half-braiding with a line
of degree one is the scalar $\lambda\in\{\pm1\}$. Put
\[
 \one=(0,1),\qquad e=(0,-1),\qquad m=(1,1),\qquad \psi=em .
\]
All four objects are invertible and square to the unit. The electric
line $e$ has self-braiding $+1$ and double braiding $-1$ with $m$.
Starting with the positive ribbon pivot $j_0$, take $j=j_0\chi_m$.
Since $\chi_m^2=1$, the new twist is again ribbon. Both the
dimension and the twist of $e$ change from $+1$ to $-1$, while
its self-braiding remains $+1$.

The regular algebra $A=\one\oplus e$ of the copy of
$\operatorname{Rep}(\cyc2)$ is connected \'etale and Lagrangian
\cite[Example~3.6(ii)]{DMNO}.
In the order above its multiplicity vector is $n=(1,1,0,0)^t$.
We have $d_j(A)=0$ and $\theta_A\ne\id_A$. To test for a pivot
on $\D_A$, we use all four rows. Equation~\eqref{Srow} gives
\[
                \frac{(Sn)_g}{S_{g0}}=1-\chi_g(e).
\]
\begin{center}
\begin{tabular*}{.72\linewidth}{@{\extracolsep{\fill}}cccc@{}}
\toprule
$g$ & $\chi_g(e)$ & $(Sn)_g/S_{g0}$ & $\ord(g^2)$\\
\midrule
$\one$ & $1$  & $0$ & $1$\\
$e$    & $1$  & $0$ & $1$\\
$m$    & $-1$ & $2$ & $1$\\
$\psi$ & $-1$ & $2$ & $1$\\
\bottomrule
\end{tabular*}
\end{center}
The unit row vanishes, but the rows $m$ and $\psi$ both survive.
Each gives $\ord(g^2)=1$, so Theorem~\ref{main:modular} yields
$h(\D_A)=0$. The boundary admits a spherical structure even though
the algebra has dimension zero for the chosen ribbon pivot.
We return to this distinction in Section~\ref{sec:LZdata}.

\subsection{Detecting height by one constituent}
Write $W=\univ(\D)$ additively. It is abelian since $\D$ is braided.
Let $S_B\le W$ be the subgroup generated by the degrees of the simple
constituents of $B$. A character of $W$ acts trivially on $B$
exactly when it factors through $W/S_B$.

\begin{cor}[A single constituent]\label{witness}
If $P\ne0$, the marked abelian group $(H,a)$ of $\D_A$ is
\[
              (W/S_B,\ \deg Y+S_B)
             \qquad\text{for any simple }Y\subset P .
\]
Whether or not $P$ vanishes, for every integer $r\ge0$ one has
\[
 h(\D_A)>r\quad\Longleftrightarrow\quad
 \exists\, X\subset A\ \text{simple with }\theta_X=-1
                  \text{ and }\deg X\in 2^{r+1}W .
\]
In particular $\D_A$ has no pivot exactly when a negative-twist
constituent lies in $\D_{\ad}$. It has no spherical pivot exactly
when such a constituent has degree in $2W$.
\end{cor}

\begin{proof}
For $P\ne0$, Proposition~\ref{iso} identifies $\widehat H$ with the
characters of $W$ trivial on $S_B$. Dualizing gives $H\simeq W/S_B$.
Evaluation at $a$ is evaluation on $e$ by Proposition~\ref{bridge},
hence on every simple $Y\subset P$ by the formula for $\lambda^g$.

In fact the degrees occurring in $B$ fill $S_B$, and those in $P$
fill the indicated coset. To see this, the multiplication of any two
simple subobjects $X,Y\subset A$ is nonzero. Choose a copy of $X^*$
pairing nontrivially with $X$ under $\pi m$. If $m$ vanished on
$X\otimes Y$, associativity on $X^*\otimes X\otimes Y$, restricted
to the unit summand of the first two factors, would make a nonzero
multiple of the inclusion of $Y$ vanish. Products have the product
sign and the sum of the degrees. Thus the even support is a finite
submonoid, hence a subgroup. Multiplication by its elements fills
the entire odd coset.

Now $a\in 2^{r+1}H$ precisely when this coset meets $2^{r+1}W$,
and $a=0$ precisely when it contains zero. This proves the assertions.
For $P=0$ the height is zero and there are no negative constituents.
\end{proof}

\begin{samepage}
The odd constituents give the same class in $W/S_B$, but their
degrees in $W$ can have different $2$-heights. The largest is
$h(\D_A)$, with empty maximum zero. Each row below is an equivalence.

\begin{center}
\begin{tabular*}{.9\linewidth}{@{\extracolsep{\fill}}lc@{}}
\toprule
Property of $\D_A$ & Degree of some simple $X\subset A$ with $\theta_X=-1$\\
\midrule
No pivotal structure & $\deg X=0$\\
No spherical structure & $\deg X\in 2W$\\
Height greater than $1$ & $\deg X\in 4W$\\
Height greater than $2$ & $\deg X\in 8W$\\
\bottomrule
\end{tabular*}
\end{center}
\end{samepage}

\subsection{A criterion for realization at a given rank}
If the ambient category has no nontrivial invertible objects,
the multiplicities and twists in a Lagrangian algebra can suffice
to verify the condition on $d$ in Theorem~\ref{universality}.

\begin{cor}\label{smallrank}
Suppose $A$ is Lagrangian and $\Inv(\D)=1$. Put $d=\sum_i n_i^2$.
Then $\rk(\D_A)=d$. Suppose some constituent of $A$ has twist $-1$.
Then $\D_A$ has no pivot. If also $d<60$, then
$\univ(\D_A)=\univ(\widetilde{\D_A})=1$, and $d$ satisfies
Theorem~\ref{universality}\textup{(ii)}.
\end{cor}

\begin{proof}
The rank formula is \cite[Proposition~2.1]{LZ}. To recall its proof,
put $\C=\D_A$. Under $\D\simeq Z(\C)$ the algebra $A$ corresponds
to $I(\one)$, where $I$ is the right adjoint of the forgetful
functor $V:Z(\C)\to\C$. We call $I$ induction to the center.
The left and right adjoints of $V$ agree on objects by semisimplicity,
so the induction formula \cite[Proposition~5.4]{ENO} gives
\[
             VI(\one)\simeq\bigoplus_{X\in\Irr(\C)} X\otimes X^* .
\]
The multiplicity of $\one$ on the right is $\rk(\C)$. By adjunction
it is also $\dim_\CC\operatorname{End}_{\D}(A)=\sum_i n_i^2$.

Since $\Inv(\D)=1$, the only row in Theorem~\ref{main:modular} that could
contribute is the unit row. A negative twist rules it out by
\eqref{twisttest}. If $d<60$, apply Lemma~\ref{perfect} to
$\C$ using $Z(\C)\simeq\D$. Equation~\eqref{trivialmark} gives
$\univ(\SphC)=1$, and Theorem~\ref{main:realization} realizes every marked group
with the asserted rank factor $d$.
\end{proof}

\section{Boundary fusion categories}\label{sec:bulk}

How much of $h(\C)$ does the braided category $Z(\C)$ determine?
Two fusion categories are categorically Morita equivalent precisely
when their Drinfeld centers are braided equivalent
\cite[Theorem~3.1]{ENOmod}. A Lagrangian algebra $A$ in a modular
category $\D$ gives a braided equivalence $\D\simeq Z(\D_A)$ by
\cite[Corollary~4.1]{DMNO}. We call $\D$ the \emph{bulk} and
$\D_A$ a \emph{boundary}. We will keep the bulk fixed and vary
the Lagrangian algebra to obtain different boundary heights.

\subsection{Local modules in the Lagrangian case}
For the next three subsections assume that $A$ is Lagrangian and
$P\ne0$. By Lemma~\ref{even}, $\FP(\R)=4$.
Since $\overline A$ is Lagrangian in $\R$, we have
$\R\simeq Z(\R_{\overline A})$ by \cite[Corollary~4.1]{DMNO}.
The category $\R_{\overline A}$ has Frobenius--Perron dimension two.
It is therefore pointed, meaning all simple objects are invertible,
and is equivalent to $\vct_{\cyc2}^{\omega}$, the category of binary
graded vector spaces with associator given by one of the two
classes in $H^3(\cyc2,\CC^\times)$. Thus the braided possibilities
are the toric code and double semion, corresponding to $k=0$ and
$k=1$ for the cocycle $\omega(a,b,c)=(-1)^{kabc}$ on binary degrees.

A degree-$a$ line in the center
is specified by a half-braiding $r$ with the generator satisfying
$r^2=(-1)^{ka}$. The hexagon gives the product
$(a,r)(b,s)=(a+b,(-1)^{kab}rs)$, so both groups of simples are
$(\cyc2)^2$. Under the center equivalence $\one\oplus e$ corresponds
to the induction of the unit. By adjunction this is the sum of the
two degree-zero lines, so $e$ is the electric line $(0,-1)$.
The other two lines, $x$ and $ex$, have double braiding $-1$ with $e$.
The self-braiding of $x$ is a square root of $(-1)^k$.
Since $x^2=\one$ and $\theta_e=-1$, balancing gives
\[
  (\theta_{\one},\theta_e,\theta_x,\theta_{ex})=(1,-1,q_0,q_0),
       \qquad q_0^2=(-1)^k .
\]
Thus $e$ has twist $-1$ and self-braiding $+1$.

\subsection{Lifting a prescribed local character}
The row test asks whether \emph{some} ambient character detects $e$.
We can now prescribe its restriction to $\R$. The two possible
local characters are indexed by $x$ and $ex$ because precisely
these objects have double braiding $-1$ with $e$.

A pivot on $\D$ differs from $j$ by a unique $\chi_g$ and has
associated twist $\theta\chi_g$. To keep this twist trivial on $B$
one must take $g\in K_B$. By Proposition~\ref{iso} the induced
modification on $\R$ has label $f(g)$. We call such a $g$ a lift
of the local label.

\begin{cor}\label{indiv}
The modifications of the inherited ribbon pivot on $\R$ that make
the twist of $e$ trivial have labels $x$ and $ex$. A given label
$y\in\{x,ex\}$ lifts if and only if $Uy$ contains an invertible
simple object of $\D$. It has a ribbon lift if and only if such a
summand can be chosen of order dividing two.
\end{cor}

\begin{proof}
By the description of restriction in Proposition~\ref{iso}, the
question is whether $f(g)=y$ for some $g\in K_B$. Adjunction gives
\[
       \Hom_\D(g,Uy)\simeq\Hom_{\T}(F_B(g),y).
\]
For invertible $g$, both modules on the right are invertible. A
nonzero morphism is therefore an isomorphism and implies locality
of $F_B(g)$. The modified twist preserves ribbon duality precisely
when $\chi_g^2=1$, equivalently $g^2=1$.
\end{proof}

One can test a specified label using its column $([Uy:X_i])_i$ of
the branching matrix. A nonempty fiber is $gL$ where $L=\ker f$
consists of the invertible summands of $B$. The fiber contains an
element of order dividing two if and only if $g^2\in L^2$. In general,
when there is a lift, the minimum order over the \emph{union}
$f^{-1}(\{x,ex\})$ is $2^{h(\D_A)+1}$ by \eqref{twisttest}. Every local
character has order at most two, even when every lift has large order.

\subsection{Central charge}
The multiplicative central charge of a modular category $\mathcal M$
is $\xi(\mathcal M)=\sum_i d_i^2\theta_i/\sqrt{\sum_i d_i^2}$, where
$d_i$ and $\theta_i$ are the dimensions and twists of the simple
objects and the square root is positive. The preceding twist list gives
$\xi(\R)=q_0$. Since $B$ has trivial twist and nonzero dimension,
the Gauss sum identity of \cite[Theorem~4.5]{KO} implies
\begin{equation}\label{charge}
             \xi(\D)^2=\xi(\R)^2=(-1)^k.
\end{equation}
Squaring removes the sign of the compatible square root, which differs
from the positive one if $d(B)<0$. The remaining algebra
$\one\oplus e$ has dimension zero and nontrivial twist. Its local
modules form $\vct$, but the hypotheses of the same charge identity
fail at this second step.

\subsection{The Lin--Zheng algebra}\label{sec:LZdata}
We return to Proposition~\ref{seed}. Denote by $\D_0$ and $A_0$
the modular category and Lagrangian algebra of
\cite[\S\S3--4]{LZ}, so that $\F=(\D_0)_{A_0}$. We can read off
the obstruction directly from a constituent of $A_0$.

The only invertible simple of $\D_0$ is the unit
\cite[proof of Lemma~3.1]{LZ}. Put $t=\exp(2\pi i/16)$.
The decomposition in \cite[\S4, equation~(6)]{LZ} includes the term
\[
                  U_\sigma^\gamma\boxtimes U_\sigma\boxtimes P_1 .
\]
Here $\sigma$ is the noninvertible simple in the Ising fusion rules
of Section~\ref{sec:components}. Forgetting its module structure gives
an object $U_\sigma$ with two distinct simple summands
\cite[Lemma~4.1]{LZ}. Similarly, $P_1$ underlies a generator of the
pointed local category of order four. The Galois automorphism $\gamma$
sends $t$ to $t^3$. Before conjugation or reversal, the twists on
$U_\sigma$ and $P_1$ are $t^5$ and $t^{14}$. The transported twist
on the first factor is $t^{15}$, and the second factor has reversed
braiding and twist. Hence the twist on each simple constituent of
this term is
\[
                       t^{15}t^{-5}t^{14}=t^{24}=-1 .
\]
In particular $\theta_{A_0}\ne\id_{A_0}$. By Corollary~\ref{smallrank},
$\F$ has no pivot. The multiplicities in the same decomposition
are one on $32$ simples and two on four others
\cite[Lemma~4.1 and equation~(6)]{LZ}. Thus
$\rk(\F)=32+4\cdot2^2=48<60$, and the same corollary recovers
both trivial grading groups. This gives a second proof of
Proposition~\ref{seed} using the algebra data.

The toric code example on page~\pageref{ex:toric} and the Lin--Zheng
algebra have the same vanishing unit row. The other invertible rows
decide whether a pivotal structure exists.
\begin{center}
\begin{tabular*}{.92\linewidth}{@{\extracolsep{\fill}}lcccc@{}}
\toprule
Example & $d_j(A)$ & $\theta_A$ & Surviving invertible rows & Height\\
\midrule
Modified toric code & $0$ & Nontrivial & $m,\psi$ & $0$\\
Lin--Zheng          & $0$ & Nontrivial & None     & $\infty$\\
\bottomrule
\end{tabular*}
\end{center}

\subsection{Ribbon structures on the centers}
A fusion category whose center admits a ribbon structure has a
boundary presentation by inducing the tensor unit to its center.
We verify this hypothesis for all the realizations in
Corollary~\ref{rank48}.

\begin{prop}[Ribbon centers of the realizations]\label{ribbon}
Every category $\C(\Gamma,c)$ of Corollary~\ref{rank48} admits a
presentation as in
Theorem~\ref{main:modular}. In particular the modular formula attains every
height, including infinity.
\end{prop}

\begin{proof}
Use $\D_0\simeq Z(\F)$ and $A_0$ from Section~\ref{sec:LZdata}.
Let $B_0$ be the even part of $A_0$ and $\R_0=(\D_0)_{B_0}^0$. Proposition~\ref{bridge} gives
\[
 Z(\widetilde\F)\simeq\D_0\boxtimes\R_0^{\rev}.
\]
Under this equivalence the central sign corresponds to the electric
line in the second factor. Indeed the latter forgets to the sign, and
two half-braidings on the same invertible object differ by a tensor
automorphism of the identity, which is trivial by Proposition~\ref{seed}.

Give the second factor its positive ribbon structure as the reverse
of the center of $\vct_{\cyc2}^{\omega}$, so the electric line has
twist $+1$. This is a choice of ribbon structure on the center and
need not induce the original dimensions in $\widetilde\F$.
In the product with $Z(\vct_\Gamma)$ use the standard ribbon structure
on that factor. The line $\ell_c$ with ordinary interchange has twist
$+1$ as well. Consequently $L=\one\oplus b$ is twist-free in
$Z(\T)$ for $\T=\widetilde\F\boxtimes\vct_\Gamma$. Schauenburg's
equivalence \cite[Theorem~3.20]{DMNO} gives
\[
 Z(\C(\Gamma,c))\simeq Z(\T)_L^0 .
\]
The latter is ribbon by \cite[Theorem~1.17]{KO} and nondegenerate by
\cite[Corollary~3.30]{DMNO}. Inducing the unit now gives the required
presentation.
\end{proof}

\subsection{The effect of changing the algebra}
The center $\D_0$ in Section~\ref{sec:LZdata} and the center in
\cite[Theorem~2.1]{LWZ} both have multiplicative central charge $-1$
\cite[Remark~2.2]{LWZ}. By \eqref{charge}, passing to the even part
in both examples gives local modules braided equivalent to the toric
code.

We now fix the ambient modular category, also called the bulk, and
vary its Lagrangian algebra.

\Needspace{9\baselineskip}
\begin{theorem}[One bulk, many boundary heights]\label{onebulk}
Fix $R\ge1$ and choose either the toric code or double semion as a
braided category. There is one modular category with Lagrangian
algebras $A_0,\ldots,A_R,A_\infty$ whose module categories have
heights $0,\ldots,R,\infty$, respectively. All these algebras have
nontrivial twist. If $B_i$ is the even part of $A_i$ in this modular
category $\D$, then each $\D_{B_i}^0$ is braided equivalent to the
chosen category.
\end{theorem}

\begin{proof}
Take $\E_i=\C(\cyc{2^{i+1}},2^i)$ for $1\le i\le R$
and $\E_\infty=\C(1,1)$. Thus $h(\E_i)=i$ for every index,
including infinity. Equip $\D_i=Z(\E_i)$ with a ribbon structure
supplied by Proposition~\ref{ribbon}. The modular category
$\D_i\boxtimes\D_i^{\rev}$ is braided equivalent to the center of each
of the fusion categories
\[
        \D_i \qquad\text{and}\qquad \E_i\boxtimes\E_i^{\mathrm{op}}.
\]
Here $\mathrm{op}$ reverses the order of the tensor factors, while
$\rev$ reverses the braiding and keeps the tensor product. The first identification
uses nondegeneracy and the second uses the center of a product and
$Z(\E_i^{\mathrm{op}})\simeq Z(\E_i)^{\rev}$. These two fusion categories
are therefore Morita equivalent \cite[Theorem~3.1]{ENOmod}. They have
heights $0$ and $i$, respectively. Indeed, the ribbon pivot on $\D_i$ is
spherical. Reversing tensor products exchanges left and right duality.
A pivot gives the corresponding pivot for the reversed product, with
left and right dimensions interchanged. Applying this twice gives
the inverse correspondence, so the slope orders are unchanged.
Now apply Corollary~\ref{prod}. Induction of the unit in the two presentations
provides the required pair of algebras in this factor.

Form the product of these modular categories over $i$. Taking the
first algebra in every factor realizes height zero. Switching just
factor $i$ to the second realizes height $i$ by Corollary~\ref{prod},
since modules over a product algebra are the product of the module
categories. The bulk has multiplicative charge one because each
reverse factor has inverse charge.

Finally tensor this common bulk with the chosen four-dimensional
center, changing its positive ribbon structure by the double-braiding
character of $x$ so that the electric line $e$ has twist $-1$.
This character has order two, so the result is ribbon. Tensor every
algebra with $\one\oplus e$. The added boundary is pointed and hence
admits a spherical structure, so all heights are unchanged. The new
algebras contain a negative-twist electric line and the common
squared charge is $(-1)^k$. Equation~\eqref{charge} forces the
claimed braided type for each local module category.
\end{proof}

In particular, Morita equivalent categories can have different pivotal heights.
Even the bulk together with the braided type of the intermediate
local modules leaves the height undetermined.

\section{Further questions}\label{sec:questions}

\subsection*{Minimum rank}
For $r\geq1$, let $m_r$ be the minimum rank of a fusion category of
height $r$. A slope of minimum order induces a faithful grading by
a cyclic group of order $2^r$, whose neutral component is spherical
for that pivot. Each component contains a simple, so
\[
                    2^r\le m_r\le 96\cdot 2^r .
\]
What is the best uniform upper bound for $m_r/2^r$? Even the
value of $m_1$ would be of interest.

\subsection*{Braided categories}
For braided categories the attainable heights are downward closed.
Indeed, for a braided category $\F$ the braiding lifts to $\widetilde\F$, with
transparent sign, meaning that the sign has trivial double braiding
with every object \cite[proof of Theorem~5.4]{LR}. Give $\vct_{\cyc{2N}}$ its symmetric
interchange. The diagonal
object in \eqref{construction} is then transparent, so all modules over
$\one\oplus b$ are local. Proposition~\ref{cyclicquot} therefore gives
$\PP_N(\F)$ a braiding.
Proposition~\ref{roots} now gives every smaller finite height. In
particular, a single nonpivotal braided example would give all finite
heights. It remains to determine whether positive height occurs in
the braided case.

\subsection*{Fusion rules}
The computation in Section~\ref{sec:height} uses the fusion rules of
the sphericalization. It would be useful to decide whether
two fusion categories with identical fusion rules after relabeling
their simple objects can have different heights. The examples of
Section~\ref{sec:examples} establish the
weaker separation at fixed ordinary universal grading group and rank.

\section*{Acknowledgements}
The author used GPT-6.3 Astra to help develop and check the proofs
and to revise the exposition.

\end{document}